\documentclass{article}
\usepackage{jheppub}
\usepackage{graphicx} %
\usepackage{amsmath,amssymb,commath,braket}
\usepackage[most]{tcolorbox}
\usepackage{mathtools}
\usepackage{cleveref}
\usepackage{bbm}
\usepackage{caption}
\usepackage{subcaption}
\usepackage{soul}
\usepackage{cancel}
\usepackage{orcidlink}
\usepackage{placeins}
\usepackage{multirow}
\usepackage{multicol}
\tcbset{
  boxsep=0.6mm, left=1.6mm, right=1.6mm, top=1.0mm, bottom=1.0mm,
  arc=0.8mm, boxrule=0.4pt, fontupper=\fontsize{7.6}{9.0}\selectfont,
  valign=top,
}
\newtcolorbox{reqbox}[1][]{colback=blue!5, colframe=blue!55!black, #1}
\newtcolorbox{condbox}[1][]{colback=orange!8, colframe=orange!65!black, enhanced, frame style={dashed}, #1}
\newtcolorbox{outbox}[1][]{colback=green!8, colframe=green!35!black, #1}
\newtcolorbox{t2box}[1][]{colback=violet!8, colframe=violet!55!black, #1}

\newcommand{\stagehead}[2]{%
  {\color{black!75}\fontsize{9.5}{10.5}\selectfont\textbf{#1}}\hspace{2.5mm}%
  {\color{black!55}\fontsize{7.8}{9.0}\selectfont #2}\par\vspace{1mm}%
}
\newcommand{\bx}[1]{\textbf{#1}\\}

\newcommand{\DC}[1]{{\color{blue} [DC: #1]}}

\arxivnumber{IPPP/26/103}

\title{Galactic microlensing constraints on extended dark objects}

\author[a]{Djuna Croon \orcidlink{0000-0003-3359-3706}}\emailAdd{djuna.l.croon@durham.ac.uk}
\author[b,c]{Digvijay Roy Varier\,\orcidlink{0000-0002-4695-7428}}\emailAdd{digvijayroyvarier@berkeley.edu}

\affiliation[a]{Institute for Particle Physics Phenomenology, Department of Physics, Durham University, Durham DH1 3LE, U.K.}
\affiliation[b]{Leinweber Institute for Theoretical Physics, University of California, Berkeley, CA 94720, USA}
\affiliation[c]{Ernest Orlando Lawrence Berkeley National Laboratory, Berkeley, CA 94720, USA}

\abstract{
Gravitational microlensing constrains dark matter in the form of extended dark objects (EDOs), with a sensitivity that depends on both their physical size and internal density profile. We develop a general framework for recasting Galactic microlensing constraints on point-like lenses, such as primordial black holes (PBHs), into constraints on EDOs with a range of density profiles. Our approach incorporates the effects of lens structure, Galactic halo models, velocity distributions, observational detection efficiencies, and foreground populations. We validate the framework by reproducing published microlensing constraints and apply it to the OGLE-III+IV survey to derive the most stringent current bounds on EDOs. 
We find that objects with radii enclosing 90\% of their mass of up to $300\,R_\odot$ can constitute at most approximately $0.6\%$ of dark matter near the peak sensitivity.
To facilitate the reinterpretation of existing and future microlensing searches, we release a publicly available, user-friendly software package, \texttt{EMC\textsuperscript{2}}, which accommodates a broad range of lens profiles and user-defined astrophysical assumptions. }

\begin{document}
\maketitle

\section{Introduction}\label{sec:intro}
Gravitational microlensing provides a direct probe of dark matter (DM) in the form of compact or semi-compact objects, relying only on their gravitational interaction with light.  It has consequently played an important role in searches for massive compact halo objects and primordial black holes (PBHs)~\cite{Carr:2020gox,Green:2020jor,Green:2026xhw}, beginning with the original proposal of Paczy\'nski~\cite{Paczynski:1985jf} and the development of the corresponding event-rate formalism~\cite{Griest:1990vu}.  A succession of surveys towards the Magellanic Clouds, the Galactic bulge, and M31 have since constrained the abundance of compact objects over many decades in mass~\cite{MACHO:2000qbb,Wyrzykowski:2011tr,Blaineau:2022nhy}, including EROS-2~\cite{Tisserand:2006zx}, OGLE~\cite{Niikura:2019kqi,Mroz:2017mvf,Mroz:2024wia,Mroz:2025xbl}, and Subaru/HSC~\cite{Niikura:2017zjd,Smyth:2019whb,Sugiyama:2026kpv}.  More recently, two decades of OGLE observations towards the Large Magellanic Cloud have substantially extended the sensitivity to long-duration events and strengthened microlensing constraints on compact DM over a broad range of masses~\cite{Mroz:2024mse,Mroz:2024wag}.

PBHs are only one possible realisation of macroscopic DM. A wide range of models predict gravitationally bound dark structures with a non-negligible physical extent, including boson stars~\cite{Kaup:1968zz,Ruffini:1969qy,Colpi:1986ye,Schunck:2003kk,Liebling:2012fv,Croon:2018ybs}, axion stars and miniclusters~\cite{Hogan:1988mp,Kolb:1993zz,Visinelli:2017ooc}, and DM subhalos~\cite{Erickcek:2011us,Ricotti:2009bs,Blinov:2021axd,Croon:2026hkb}. Their microlensing phenomenology only coincides with that of a point lens in the limit that they are small compared to the Einstein radius.  Once the size of the lens becomes comparable to this scale, both the magnification profile and the cross section for producing a detectable event depend on the projected mass distribution of the lens. Depending on its density profile, increasing the lens size can suppress the maximum magnification, alter the characteristic event duration, or introduce additional critical curves and caustics~\cite{Croon:2025yfj,SinghBhandari:2025ssx}. These effects have been studied for axion miniclusters and related compact structures~\cite{Fairbairn:2017sil,Croon:2020wpr,Croon:2020ouk,Fujikura:2021omw,Fairbairn:2017dmf,Bai:2020jfm,Sugiyama:2021xqg,Cai:2022kbp,Ansari:2023cay,DeRocco:2023hij,Croon:2026uqm}, and in Refs.~\cite{Croon:2020wpr,Croon:2020ouk} one of the authors of this work developed a general treatment of microlensing by extended dark objects (EDOs). Using EROS-2 and OGLE-IV data, and subsequently Subaru/HSC observations including finite-source effects, it was shown explicitly that microlensing constraints can depend strongly on both the physical size and internal mass profile of the lens. More recently, the phenomenology of extended-lens light curves has also been explored as a way of distinguishing EDOs from point lenses~\cite{CrispimRomao:2024nbr,CrispimRomao:2025pyl}, while Ref.~\cite{Croon:2024jhd} assembled constraints on a common set of EDO profiles and size conventions.

Reinterpreting a microlensing search for a different lens population requires more information than the published exclusion curve.  For an assumed lens population, the expected number of detected events is given by
\begin{equation}
    N_{\rm exp}
    =
    N_\star T_{\rm obs}
    \int {\rm d}t_E\,
    \epsilon(t_E)\,
    \frac{{\rm d}\Gamma}{{\rm d}t_E},
    \label{eq:Nexp_intro}
\end{equation}
where $\epsilon(t_E)$ is the experimental detection efficiency and ${\rm d}\Gamma/{\rm d}t_E$ is the differential microlensing rate.  The latter depends not only on the lens mass, but on the source distance, the spatial and velocity distributions of DM along the line of sight, and, for an EDO lens, on its density profile and physical size.  Consequently, a constraint quoted for point-like PBHs cannot in general be mapped onto an EDO constraint by a simple rescaling of the lens mass or Einstein radius.

This separation between experimental and astrophysical ingredients is important even in the point-lens limit~\cite{MACHO:1994ovs,Hawkins:2015uja,Calcino:2018mwh,Garcia-Bellido:2024yaz,Perkins:2026yks,Garcia-Bellido:2026zac,Morales-Zapien:2026wvk}.  Ref.~\cite{Green:2017qoa} demonstrated that PBH microlensing constraints towards the Magellanic Clouds can change appreciably under variations of the Galactic DM density and velocity distributions, with particularly large effects on the mass range probed by long-duration searches. More recently, Ref.~\cite{Green:2025dut} traced this dependence directly through the differential event-rate distribution, showing that different regions of PBH parameter space probe different lens distances and velocity regimes.  These astrophysical dependences carry over to extended lenses, but are then compounded by the dependence of the detectable cross section on the internal lens profile. It is therefore useful to keep the survey efficiency, Galactic model, source population, and lens model as explicit and interchangeable components of the calculation.

In this work we develop a public framework for performing such recasts, the EDO Microlensing Constraint Calculator (\texttt{EMC\textsuperscript{2}}). Given an experimental efficiency curve, the code computes the expected microlensing event rate for user-specified choices of source distance, DM density and velocity distributions, and lens mass profile.  Extended lenses are characterised by their total mass and physical extent, which we parameterise by $R_{90}$, the radius containing $90\%$ of the lens mass, allowing different density profiles to be compared using a common size convention.  The point-lens result is recovered continuously in the sufficiently compact limit.  This makes it possible both to reproduce the PBH constraint associated with a given experimental setup and to propagate the same observational efficiency and astrophysical assumptions to an arbitrary supported EDO profile.  

We validate the framework through three example scenarios. Firstly, we reproduce representative EROS-2 and OGLE constraints used in Ref.~\cite{Croon:2020wpr}, including both the PBH limit and its extension to finite-sized lenses.  Secondly, in the point-lens limit we reproduce the dependence of the inferred PBH constraints on the assumed Milky Way halo and velocity model studied in Refs.~\cite{Green:2017qoa,Green:2025dut}. We generalise this comparison to EDO lenses, demonstrating how astrophysical uncertainties and the finite extent of the lens enter simultaneously. Finally, we apply the framework to current microlensing data, including the 20-year OGLE search towards the LMC~\cite{Mroz:2024mse}, and derive updated constraints on representative extended-object profiles over the range in which the point-source approximation is applicable. These results supersede the limits derived in Ref.~\cite{Croon:2020wpr}.

\section{Microlensing by extended objects}\label{sec:review}

The limits on EDOs depend not only on the mass and density profile of the lenses, but also on the assumed distribution of DM in the Galactic halo, the properties of the observational survey, and the statistical treatment of candidate events. We briefly review these ingredients below, emphasising the assumptions that can vary between analyses.

In this section we focus on the default choices made in the \texttt{EMC\textsuperscript{2}} tool\footnote{\texttt{EMC\textsuperscript{2}} is made available via \href{https://github.com/digvijayroyvarier/EMC2---EDO-Microlensing-Constraint-Calculator}{github} \cite{EMC2}.}, though indicate where different assumptions can be added by the user. For convenience, we summarize the key choices in a flowchart in App.~\ref{app:flowchart}.

\subsection{Extended lens equation and magnification}
For a lens of mass $M$ at distance $D_{\rm L}$ from the observer, and a source star at distance $D_{\rm S}$, the Einstein radius of a point-like lens is
\begin{equation}
R_{\rm E} = \sqrt{\frac{4GM}{c^2}
\frac{D_{\rm L}(D_{\rm S}-D_{\rm L})}{D_{\rm S}}}
= \theta_{\rm E} D_{\rm L}.
\label{eq:RE}
\end{equation}
The magnification of an \emph{extended} object depends on its mass distribution projected onto a plane perpendicular to the line of sight. Assuming a spherically symmetric density profile $\rho(r)$, the projected mass enclosed within a cylinder of radius $R$ is
\begin{equation}
M_{\rm 2D}(<R)
=2\pi\int_0^R dR'\,R'\,\Sigma(R'),
\qquad
\Sigma(R)=\int_{-\infty}^{\infty}dz\,
\rho\left(\sqrt{R^2+z^2}\right),
\label{eq:projected_mass}
\end{equation}
where $\Sigma(R)$ is the surface mass density. The lens equation can then be expressed in dimensionless form as
\begin{equation}
u=t-\frac{m(|t|)}{t},
\qquad
m(s)\equiv\frac{M_{\rm 2D}(<sR_{\rm E})}{M},
\label{eq:lens_extended}
\end{equation}
where $u$ and $t$ are the source and image positions in units of the point-like Einstein radius, respectively. Here $u\geq 0$, while $t$ is a signed coordinate along the source--lens axis, allowing images to form on either side of the lens.

For a given source position $u$, the image positions $t_i$ are obtained by solving Eq.~\eqref{eq:lens_extended}. Since gravitational lensing conserves surface brightness, the magnification of each image is determined by the Jacobian of the lens mapping,
\begin{equation}
\mu_i =
\left|
\frac{t_i}{u}\frac{dt_i}{du}
\right|
=
\left|
\left(1-\frac{m(N_i^{\rm EDO})}{(N_i^{\rm EDO})^2}\right)
\left(1+\frac{m(N_i^{\rm EDO})}{(N_i^{\rm EDO})^2}
-\frac{m'(N_i^{\rm EDO})}{N_i^{\rm EDO}}\right)
\right|^{-1},
\qquad N_i^{\rm EDO}=|t_i|,
\label{eq:extended_magnification}
\end{equation}
where $m'(s)=dm/ds$. The two factors correspond to the tangential and radial eigenvalues of the lens mapping. The total magnification is obtained by summing over all images,
\begin{equation}
\mu(u)=\sum_i\mu_i.
\label{eq:total_magnification}
\end{equation}
A point-like lens deflecting light of a point-source gives two images, though one may contribute negligibly to the magnification. 
Unlike a point-like lens, an extended object can produce additional images and critical curves, depending on its density profile and characteristic radius. 

In the point-like limit, $m(s)=1$ for $s>0$, and the familiar expression
\begin{equation}
\mu(u)=\frac{u^2+2}{u\sqrt{u^2+4}}
\label{eq:PLmag}
\end{equation}
is recovered.
An event is conventionally defined by a magnification exceeding $\mu_{\rm T}=1.34$, corresponding to $u<1$ in \eqref{eq:PLmag}. For an extended lens, the magnification also depends on the density profile and characteristic radius. 
There are two clear limits: objects much smaller than $R_{\rm E}$ approach the point-like limit, while sufficiently diffuse objects produce negligible magnification. At intermediate radii, however, the details of the density profile become important, with the dependence on the lens radius not necessarily being monotonic \cite{Croon:2020wpr,Croon:2020ouk,Croon:2026uqm}. In particular, extended lenses can generate additional images and caustics, potentially increasing their detectability relative to point-like objects of the same mass.
To quantify this, following Ref.~\cite{Croon:2020wpr}, we define the threshold impact parameter $u_{\rm T}$ as the largest dimensionless source-lens separation for which the magnification remains above a chosen detection threshold $\mu_{\rm T}$ at all smaller separations,
\begin{equation}
    \mu(u) \geq \mu_{\rm T}
    \qquad \forall\, 0 \leq u \leq u_{\rm T}.
\end{equation}
This prescription excludes disconnected regions of above-threshold magnification that may arise in the vicinity of caustics. For the conventional choice $\mu_{\rm T}=1.34$, a point-like lens has $u_{\rm T}\simeq 1$, while for extended objects $u_{\rm T}$ depends on the lens mass, radius, density profile, and lensing geometry. This threshold impact parameter can therefore be interpreted as an effective efficiency of an extended lens with respect to a point-like lens.

We characterise the spatial extent of a lens through $R_{90}$, the radius enclosing 90\% of its total mass. This allows constraints on different density profiles to be compared in a common mass--radius plane. Representative profiles include uniform-density spheres, boson stars, Navarro--Frenk--White (NFW) halos, and power-law profiles scaling as $\rho\propto r^{-3/2}$ or $r^{-9/4}$, motivated by ultracompact and self-similar DM halos. In this work, we use the profiles defined in the appendix of Ref.~\cite{Croon:2020wpr}. However, more generally, any spherically symmetric density profile with a well-defined total mass can be considered using \href{https://github.com/digvijayroyvarier/EMC2---EDO-Microlensing-Constraint-Calculator}{\texttt{EMC\textsuperscript{2}}}. In \texttt{EMC}$^2$ the uniform sphere and the two power laws are cut off sharply at an outer radius $r_{\max}$. The NFW profile is cut off at $r_{\max}=100\,r_s$. The projected mass fractions $m(s)$ of these profiles are precomputed. Alternatively, a user-supplied $\rho(r)$ is cut off at a user-supplied $r_{\max}$ and the corresponding $m(s)$ is computed directly.

In this work we focus on (near) Galactic sources, for which the finite source size can usually be ignored. Finite-source effects become relevant when the angular size of the source star is comparable to the angular Einstein radius \cite{Gould:1993yv,Nemiroff:1994uz}.
Defining the normalised source radius$\rho_\star\equiv\theta_\star/\theta_{\rm E}$, where $\theta_\star=R_\star/D_{\rm S}$ with $R_\star$ the physical source radius, this occurs when $\rho_\star\gtrsim 1$. In terms of lens mass, this corresponds to
\begin{equation}
\begin{split}
    M\lesssim M_{\rm fs} &\equiv
\frac{c^2R_\star^2}{4G}
\frac{D_{\rm L}}{D_{\rm S}(D_{\rm S}-D_{\rm L})} \\
&=
\frac{c^2R_\star^2}{4G D_{\rm S}}\frac{x}{1-x}
\simeq 3.3\times10^{-7}\,M_\odot
\left(\frac{R_\star}{R_\odot}\right)^2
\left(\frac{8\,{\rm kpc}}{D_{\rm S}}\right)
\left(\frac{x}{1-x}\right),
\end{split}
\label{eq:mfs}
\end{equation}
where we defined $x\equiv D_{\rm L}/D_{\rm S}$.
At this mass, the Einstein crossing time is only
\begin{equation}
t_{\rm E}(M_{\rm fs})
=\left.\frac{R_E}{v_\perp}\right|_{\rho_\star=1}
=\frac{xR_\star}{v_\perp}
\simeq29\,{\rm min}
\left(\frac{R_\star}{R_\odot}\right)
\left(\frac{x}{1/2}\right)
\left(\frac{200\,{\rm km/s}}{v_\perp}\right),
\end{equation}
which is below the cadence of typical observational surveys. This is why neglecting finite-source effects and adopting the point-source magnification is a reasonable approximation for the surveys considered here. The approximation becomes less reliable for lenses close to the source, and would need to be revisited when extending the analysis to targets in other galaxies (e.g. \cite{Niikura:2017zjd,Montero-Camacho:2019jte,Smyth:2019whb,Sugiyama:2019dgt,Croon:2020ouk,Sugiyama:2026kpv}). We defer an extension of our analysis to finite source size to future updates of our code. 

\subsection{Astrophysical assumptions}

The predicted microlensing rate depends on the abundance, spatial distribution, and transverse velocities of the lenses. For a monochromatic population\footnote{Note that constraints derived on a monochromatic population can be straightforwardly generalised to any mass function \cite{Green:2016xgy,Carr:2017jsz,Bellomo:2017zsr}, a functionality implemented in \href{https://github.com/SergioSevi/EDObounds}{EDObounds} \cite{Croon:2024jhd}.} of EDOs comprising a fraction $f_{\rm EDO}$ of the DM density, the number density along a line of sight is
\begin{equation}
n_{\rm EDO}(D_{\rm L}) =
\frac{f_{\rm EDO}}{M}\rho_{\rm DM}(D_{\rm L}),
\end{equation}
where $\rho_{\rm DM}(D_{\rm L})$ is the DM mass density at the lens position. The differential microlensing event rate per source star is then given by
\begin{equation}
d\Gamma =
2u_{\rm T}R_{\rm E}\,v_\perp\,
n_{\rm EDO}(D_{\rm L})\,
p(\boldsymbol v_\perp|D_{\rm L})\,
dD_{\rm L}\,d^2\boldsymbol v_\perp,
\label{eq:rate_general}
\end{equation}
where $u_{\rm T}R_{\rm E}$ is the maximum impact parameter for a detectable event, $\boldsymbol v_\perp$ is the relative transverse velocity between the lens and the line of sight to the source, with $v_\perp=|\boldsymbol v_\perp|$, and $p(\boldsymbol v_\perp|D_{\rm L})$ is its two-dimensional probability density at the lens position. The factors $dD_{\rm L}$ and $d^2\boldsymbol v_\perp$ specify the intervals in lens distance and transverse velocity over which the rate is evaluated.

\subsubsection*{DM density profile}\label{sec:DMdensity}
The predicted event rate therefore depends on both the DM density profile and the assumed kinematics. Common choices include cored isothermal halos with approximately constant velocity dispersion and halo models with radially varying velocity distributions, such as the Evans power-law family. Even for point-like lenses, changing these assumptions can alter the inferred DM constraints. 
In this work, all Milky Way halo models are spherically symmetric about the Galactic centre. For a field at Galactic coordinates $(l,b)$ with source distance $D_{\rm S}$, a lens at $x=D_{\rm L}/D_{\rm S}$ lies at Galactocentric radius
\begin{equation}
r(x)=\left(R_\odot^2-2xD_{\rm S}R_\odot\cos l\cos b+x^2D_{\rm S}^2\right)^{1/2},
\label{eq:rlos}
\end{equation}
where $R_\odot$ is the Solar Galactocentric distance ($R_\odot=8.5\,$kpc by default). In \texttt{EMC\textsuperscript{2}}, we have implemented the three Milky Way models S, B and C of Ref.~\cite{Green:2017qoa} (which follow Ref.~\cite{MACHO:1994ovs}), together with a user-defined model U. Model U can be any spherical halo: a cored, Hernquist or NFW profile (NFW is the default), the adiabatically contracted halo adopted in the OGLE-III+IV analysis of Ref.~\cite{Mroz:2024mse}, or an arbitrary density along the line of sight. In this work we use it as the contracted halo for the OGLE-III+IV LMC analysis (Subsec.~\ref{sec:currentlimits}).
\begin{itemize}
    \item Model~S is the standard cored isothermal sphere,
\begin{equation}
\rho_{\rm DM}(r)=\rho_\odot\,\frac{r_{\rm c}^2+R_\odot^2}{r_{\rm c}^2+r^2},
\label{eq:modelS}
\end{equation}
normalised to the local density $\rho_\odot$, with default values $\rho_\odot=0.008\,M_\odot\,{\rm pc}^{-3}\simeq0.30\,{\rm GeV\,cm^{-3}}$ and core radius $r_{\rm c}=5\,$kpc.
\item Models~B and~C are spherical members of the Evans power-law family~\cite{evans1993simple,evans1994power}, with potential and density
\begin{equation}
\Psi(r)=\frac{v_a^2r_{\rm c}^{\beta}}{\beta}\left(r_{\rm c}^2+r^2\right)^{-\beta/2},
\qquad
\rho_{\rm DM}(r)=\frac{v_a^2r_{\rm c}^{\beta}}{4\pi G}\,
\frac{3r_{\rm c}^2+(1-\beta)\,r^2}{\left(r_{\rm c}^2+r^2\right)^{(\beta+4)/2}}.
\label{eq:evans}
\end{equation}
The rotation curve, $v_{\rm c}^2=v_a^2r_{\rm c}^{\beta}r^2/(r_{\rm c}^2+r^2)^{(\beta+2)/2}$, scales as $v_{\rm c}^2\propto r^{-\beta}$ far outside the core. Hence $\beta<0$ ($\beta>0$) gives a rising (falling) rotation curve, and $\beta=0$ recovers a cored isothermal sphere with a logarithmic potential. Model~B ($\beta=-0.2$, $v_a=200\,$km/s) is a massive halo with $M(<50\,{\rm kpc})\simeq7\times10^{11}M_\odot$. Model~C ($\beta=0.2$, $v_a=180\,$km/s) is a light halo with $M(<50\,{\rm kpc})\simeq2\times10^{11}M_\odot$. Both have $r_{\rm c}=5\,$kpc, and all parameters of models S, B and C can be varied by the user.
\item For the OGLE-III+IV analysis, model~U is the adiabatically contracted halo of Ref.~\cite{Cautun:2019eaf}. Starting from a DM-only NFW halo with, by default, $M_{200}=0.97\times10^{12}M_\odot$ and concentration $c=9.4$, the DM responds to a baryonic model consisting of a bulge, thin and thick stellar discs, H\,\textsc{i} and H$_2$ discs, and a circumgalactic medium, according to
\begin{equation}
\begin{aligned}
M_{\rm DM}(<r)&=M_{\rm DMO}(<r)\left[0.45+0.38\,(\eta_{\rm bar}+1.16)^{0.53}\right],\\
\eta_{\rm bar}&=\frac{(1-f_{\rm bar})\,M_{\rm bar}(<r)}{f_{\rm bar}\,M_{\rm DMO}(<r)}.
\end{aligned}
\label{eq:contraction}
\end{equation}
Here $M_{\rm DMO}(<r)$ is the dark matter mass enclosed in the uncontracted halo, $M_{\rm bar}(<r)$ that of the baryons, and $f_{\rm bar}=\Omega_{\rm b}/\Omega_{\rm m}$ the cosmic baryon fraction. 
Contraction raises the DM density in the inner halo and slightly lowers it beyond $r\sim20\,$kpc. For given $(M_{200},c)$, the net effect towards the LMC is a larger optical depth than for the uncontracted NFW halo, and hence stronger constraints.
\end{itemize}
All parameters of models S, B and C, as well as $M_{200}$ and $c$ of the contracted halo, can be varied by the user. Instead of the contracted halo, model U can also be a cored profile, $\rho_0/[1+(r/r_s)^2]$, a Hernquist profile, $\rho_0/[(r/r_s)(1+r/r_s)^3]$, an NFW profile, $\rho_s/[(r/r_s)(1+r/r_s)^2]$, or an arbitrary density along the line of sight. The cored form has the same shape as model S, but is normalized by its central density and has its own velocity scale; it reproduces the density of model S for $r_s=r_c$ and $\rho_0=\rho_\odot(1+R_\odot^2/r_c^2)$.
 

\subsubsection*{Velocity}
The kinematics enter through $p(\boldsymbol v_\perp|D_{\rm L})$ in Eq.~\eqref{eq:rate_general}. We identify the timescale entering the survey efficiency with the time taken to cross the detectable region, $t_{\rm E}\equiv u_{\rm T}R_{\rm E}/v_\perp$, which reduces to the Einstein-radius crossing time for a point-like lens. For velocity distributions that are isotropic in the plane perpendicular to the line of sight, Eq.~\eqref{eq:rate_general} then gives
\begin{equation}
\frac{d\Gamma}{dt_{\rm E}}=\frac{4\pi f_{\rm EDO}\,D_{\rm S}}{M}\int_0^1dx\;v_{\rm E}^4\,G_\perp(x,v_{\rm E}),
\qquad
v_{\rm E}\equiv\frac{u_{\rm T}(\tau_M)\,R_{\rm E}(x)}{t_{\rm E}},
\label{eq:dGammadtE}
\end{equation}
where $\tau_M\equiv R_{90}/R_{\rm E}(x)$, and $G_\perp(x,v)\equiv\rho_{\rm DM}(x)\,p(v_\perp=v\,|\,x)$ is the density-weighted distribution of transverse speeds, with $\int d^2\boldsymbol v_\perp\,p=1$. Since $u_T$ depends on $M$, $R_{90}$ and $x$ only through $\tau_M$, \texttt{EMC}$^2$ tabulates $u_T(\tau_M)$ once for each profile, for $10^{-4}\le\tau_M\le100$ in steps of $0.05$, and interpolates. Lenses with $\tau_M>100$ are conservatively assumed to produce no detectable events. For $R_{90}=0$ the point-lens value $u_T=1$ is used exactly, for any profile.

For model~S and the user-defined profiles (all forms of model U), the lens velocities follow an isotropic Maxwellian. Its projection onto the plane perpendicular to the line of sight is
\begin{equation}
p(v_\perp|x)=\frac{1}{\pi v_0^2}\exp\left(-\frac{v_\perp^2}{v_0^2}\right),
\label{eq:maxwell}
\end{equation}
where $v_0=\sqrt2\,\sigma$ for a one-dimensional dispersion $\sigma$. In model~S, $v_0$ equals the circular speed, $v_{\rm c}=220\,$km/s by default, at all radii. For the user-defined profiles, $v_0$ is a constant chosen by the user, and is in general not self-consistent with the density profile. For the contracted halo, $v_0$ varies with radius instead. By default it is set to the circular velocity of the full model (dark matter plus baryons), $v_0(r)=V_{\rm c}(r)=[GM_{\rm tot}(<r)/r]^{1/2}$, as in Ref.~\cite{Mroz:2024mse}. Alternatively, it can be set to a constant or it can be obtained from the isotropic Jeans equation in the total potential,
\begin{equation}
v_0^2(r)=2\sigma^2(r)=\frac{2}{\rho_{\rm DM}(r)}\int_r^\infty dr'\,\rho_{\rm DM}(r')\,\frac{GM_{\rm tot}(<r')}{r'^2}.
\label{eq:jeans}
\end{equation}

For models~B and~C, the velocity distribution follows from the self-consistent Evans distribution function, and varies with radius. In the spherical case, the density of Eq.~\eqref{eq:evans} is the sum of two components,
\begin{equation}
\rho_1=(2+\beta)\,\frac{v_a^2r_{\rm c}^{\beta+2}}{4\pi G}\left(r_{\rm c}^2+r^2\right)^{-(\beta+4)/2},
\qquad
\rho_2=(1-\beta)\,\frac{v_a^2r_{\rm c}^{\beta}}{4\pi G}\left(r_{\rm c}^2+r^2\right)^{-(\beta+2)/2}.
\end{equation}
Each is a power of the potential, $\rho_j\propto\Psi^{\gamma_j}$, with $\gamma_1=1+4/\beta$ and $\gamma_2=1+2/\beta$. Each is therefore generated by an ergodic distribution function that is a power law in the energy. Projecting onto the plane perpendicular to the line of sight gives
\begin{equation}
G_\perp(x,v)=\sum_{j=1,2}\rho_j(r)\,\frac{\gamma_j}{2\pi\Psi(r)}\left[1-\frac{v^2}{2\Psi(r)}\right]^{\gamma_j-1},
\qquad r=r(x).
\label{eq:evans_vel}
\end{equation}
For $\beta>0$ this vanishes above the local escape speed, $v^2>2\Psi$. For $\beta<0$, where $\Psi<0$ in this convention, it has a power-law tail. For $\beta=0$ it reduces to a sum of two Maxwellians with $v_0^2=v_a^2/2$ and $v_0^2=v_a^2$.


\subsubsection*{Source-galaxy halo}
The line of sight also matters: different survey fields probe different regions of the Milky Way halo, and observations towards satellite galaxies may receive additional contributions from lenses associated with the source galaxy itself. The source distance and Galactic coordinates, as well as the adopted Solar Galactocentric distance, enter through this geometry.
For sources in a satellite galaxy, EDOs in the satellite's own dark matter halo also act as lenses. They are part of the signal, with the same $f_{\rm EDO}$, $M$ and density profile as the Milky Way population. They should be distinguished from stellar self-lensing, which contributes to the astrophysical foreground (see below). \texttt{EMC\textsuperscript{2}} models the source-galaxy halo as spherically symmetric and centred on the source, so that a lens at $x$ lies at a distance $(1-x)D_{\rm S}$ from the halo centre. This neglects the offset of individual fields from the centre of the host and the depth of the source population.\footnote{For the OGLE-III+IV analysis of Subsec.~3.3 we have tested this by placing the sources of each OGLE-IV subfield in the inclined LMC disc~\cite{vanderMarel:2001viewing,vanderMarel:2002carbon,vanderMarel:2014rotation} at their projected distance $R_p$ from the LMC centre and at the line-of-sight offset $z_s$ of the disc there, and evaluating the density and velocity of the LMC halo at $r=[R_p^2+(z_s-d)^2]^{1/2}$ instead of $r=d\equiv(1-x)D_S$. Depending on the adopted disc orientation, the point lens limit weakens by at most $12-14 \%$. It is smaller than the difference between the 90\% and 95\% upper limits. The centered approximation in \texttt{EMC\textsuperscript{2}} therefore makes the limit slightly stronger than a full treatment would, without changing our conclusions.} 
The density can take any of the user-defined forms above (except the contracted Milky Way model), and the lens velocities follow the Maxwellian of Eq.~\eqref{eq:maxwell}. For the cored, Hernquist and NFW forms, $v_0$ can be the circular velocity of the source halo itself, or obtained from the isotropic Jeans equation in the halo's own potential, or set to a constant. For an arbitrary density, only a constant $v_0$ is available. By default we adopt a Hernquist profile with $\rho_0=0.18$\,GeV\,cm$^{-3}$ and $r_s=17.1$\,kpc, corresponding to a total mass $2\pi\rho_0r_s^3\simeq1.5\times10^{11}M_\odot$ \cite{Mroz:2024mse}, with $v_0(r)=V_c(r)$ (the constant option defaults to $v_0=92$\,km/s). 
These lenses lie close to the source, $x\to1$, so their Einstein radii are small. This is therefore the population for which the point-source approximation discussed above is least reliable. The contribution can be switched off: the EROS-2 and OGLE-IV analyses of Ref.~\cite{Croon:2020wpr} include Milky Way lenses only.

\vspace{2mm}
Throughout, we make three assumptions about the spatial distribution of EDOs. First, they trace the smooth dark matter distribution, $n_{\rm EDO}=f_{\rm EDO}\rho_{\rm DM}/M$. Second, their positions are uncorrelated, so that the number of events is Poisson distributed. Third, all EDOs share the same density profile and $R_{90}$ along the entire line of sight. Since the rate is linear in the lens density, clustering of EDOs into bound groups whose centres trace $\rho_{\rm DM}$ leaves the expected number of events unchanged if taken over a long enough period. It does, however, change the statistics. Events become correlated, and the counts are over-dispersed relative to a Poisson distribution. If the groups are few and massive, there is a non-negligible probability that the narrow cones probed by a survey contain none of them, which weakens the resulting limits. A group that is not much larger than its own Einstein radius instead lenses coherently as a single object, which can itself be treated as an EDO with the mass and profile of the group. The effect of clustering on microlensing constraints on point-like lenses has been studied in e.g. Refs.~\cite{Petac:2022rio,Gorton:2022fyb}. We have not included this in the present version of \texttt{EMC\textsuperscript{2}}.

\subsection{Observational assumptions and statistical methods}
The expected number of detected events is determined by combining the theoretical event rate with the exposure and detection efficiency of the survey. For a survey field containing $N_\star$ monitored stars observed for a duration $T_{\rm obs}$, one obtains schematically
\begin{equation}
N_{\rm sig} =
N_\star T_{\rm obs}
\int dt_{\rm E}\,
\varepsilon(t_{\rm E})
\frac{d\Gamma}{dt_{\rm E}},
\label{eq:Nevents}
\end{equation}
where $\varepsilon(t_{\rm E})$ is the detection efficiency and $t_{\rm E}$ denotes the timescale used in the survey analysis.\footnote{Published detection efficiencies are generally calibrated on simulated point-lens light curves, and corresponding calibrations for arbitrary extended lens profiles are not available. We therefore adopt the published efficiencies as the best available characterisation of the survey sensitivity. 
}
For surveys with multiple fields, the expected contributions are calculated separately and summed, allowing for differences in exposure, efficiency, and line of sight. 
Then, $N_{\rm sig}$ can be compared with the observed events to derive constraints on an excess of compact objects including EDOs. 
The resulting constraints depend on the survey cadence, observing duration, and event selection criteria, which determine the timescales over which an appreciable signal can be detected. In practice, these properties are often encapsulated in published detection-efficiency curves. Different surveys (and sometimes different releases of the same survey) provide different amounts of information about candidate events and astrophysical foregrounds.


This motivates several statistical approaches. For searches with very few candidate events and negligible foreground, an upper limit on the expected signal follows directly from Poisson statistics. When individual event timescales and a model of the foreground timescale distribution are available, an unbinned likelihood retains the full information contained in the timescale distribution. Alternatively, the events can be grouped into timescale bins and the observed counts compared with the expected counts through a binned Poisson likelihood. We implement all three:
\begin{itemize}
\item Some surveys report a small number of candidate events, $N^{\rm obs}$, without a characterised foreground. In this case we treat every candidate as a potential signal event (neglecting the foreground makes this limit conservative). We require the expected number of EDO events, $N^{\rm EDO}$ of Eq.~\eqref{eq:Nevents}, not to exceed the classical Poisson upper limit $N_{\rm UL}$, defined by
\begin{equation}
\sum_{k=0}^{N^{\rm obs}}\frac{N_{\rm UL}^k}{k!}\,e^{-N_{\rm UL}}=1-{\rm CL}
\quad\Longleftrightarrow\quad
N_{\rm UL}=\tfrac12\,\chi^2_{2(N^{\rm obs}+1)}({\rm CL}),
\label{eq:poissonUL}
\end{equation}
where $\chi^2_k(p)$ denotes the $p$-quantile of the $\chi^2$ distribution with $k$ degrees of freedom. Since $N^{\rm EDO}\propto f_{\rm EDO}$, the limit is simply $f_{\rm EDO}=N_{\rm UL}/N^{\rm EDO}|_{f_{\rm EDO}=1}$. For $N^{\rm obs}=0$, $N_{\rm UL}=-\ln(1-{\rm CL})$, i.e.\ $N_{\rm UL}\simeq3.00$ at 95\% CL. 

This is the approach of Ref.~\cite{Croon:2020wpr} for EROS-2~\cite{Tisserand:2006zx}. It is also appropriate, for example, for the Subaru/HSC search towards M31~\cite{Niikura:2017zjd} and the Kepler search~\cite{Griest:2013esa}, though we do not explicitly include these here.
\item When both the timescales $t_{{\rm E},k}$ of the $N^{\rm obs}$ observed events and a model of the foreground timescale distribution, $dN^{\rm FG}/dt_{\rm E}$, are available, we use the extended unbinned Poisson likelihood
\begin{equation}
\begin{aligned}
\ln\mathcal{L}(f_{\rm EDO})&=\sum_{k=1}^{N^{\rm obs}}\ln\left[\frac{dN^{\rm EDO}}{dt_{\rm E}}+\frac{dN^{\rm FG}}{dt_{\rm E}}\right]_{t_{\rm E}=t_{{\rm E},k}}-N^{\rm EDO}-N^{\rm FG},\\
\frac{dN^{\rm EDO}}{dt_{\rm E}}&=\sum_{\rm fields}N_\star T_{\rm obs}\,\varepsilon(t_{\rm E})\,\frac{d\Gamma}{dt_{\rm E}},
\end{aligned}
\label{eq:unbinnedL}
\end{equation}
where $N^{\rm EDO}$ and $N^{\rm FG}$ are the corresponding total expected numbers of events. This retains the full information in the observed timescale distribution. The tool provides two ways to set a limit. In the frequentist approach, the limit is the value of $f_{\rm EDO}$ at which
\begin{equation}
q(f_{\rm EDO})\equiv2\left[\ln\mathcal{L}(0)-\ln\mathcal{L}(f_{\rm EDO})\right]=5.99.
\label{eq:qstat}
\end{equation}
This corresponds to 95\% CL for a $\chi^2$ distribution with two degrees of freedom, the same convention we adopt for the binned statistic below. With no observed events and no foreground, it reproduces the Poisson limit $N^{\rm EDO}=3.00$ of Eq.~\eqref{eq:poissonUL}. Note that $q$ is defined relative to the foreground-only hypothesis, $f_{\rm EDO}=0$, rather than the maximum-likelihood value $\hat f_{\rm EDO}$. The two choices differ when the data mildly prefer a signal. Alternatively, following Ref.~\cite{Mroz:2024mse}, the tool computes the Bayesian 95\% credible upper limit, using a flat prior on $f_{\rm EDO}\in[0,10]$ and the posterior $P(f_{\rm EDO})\propto\mathcal{L}(f_{\rm EDO})$. 
We use this unbinned likelihood for the OGLE-III+IV observations of the LMC~\cite{Mroz:2024mse,Mroz:2024wag}, with the foreground from LMC self-lensing and Milky Way disc lenses given in Ref.~\cite{Mroz:2024mse}.
\item Alternatively, we work under the null hypothesis that none of the observed events is caused by an EDO, as in Refs.~\cite{Niikura:2019kqi,Croon:2020wpr}. Following Ref.~\cite{Croon:2020wpr}, we do not model the astrophysical foreground explicitly. 
Instead, we take the observed number of events in each bin, $N_i^{\rm obs}$, as the foreground expectation, to which the predicted EDO signal $N_i^{\rm EDO}$ is added.\footnote{Using the observed counts as the foreground expectation avoids uncertainties associated with modelling the astrophysical foreground. The resulting exclusion limits are, however, conditional on the assumption that none of the observed events arises from EDO lenses.} The test statistic is the log-likelihood ratio between the foreground-plus-signal and foreground-only hypotheses,
\begin{equation}
\kappa \equiv -2\ln\frac{\mathcal{L}(N^{\rm obs}+N^{\rm EDO})}{\mathcal{L}(N^{\rm obs})}
= 2\sum_i\left[N_i^{\rm EDO}-N_i^{\rm obs}\ln\left(1+\frac{N_i^{\rm EDO}}{N_i^{\rm obs}}\right)\right],
\label{eq:kappa}
\end{equation}
where $\mathcal{L}(\mu)=\prod_i \mu_i^{N_i^{\rm obs}}e^{-\mu_i}/N_i^{\rm obs}!$ is the Poisson likelihood of the observed counts given expectations $\mu_i$.\footnote{Eq.~(12) of Ref.~\cite{Croon:2020wpr} contains a typographical error: the foreground and signal-plus-foreground counts, $N_i^{\rm FG}$ and $N_i^{\rm SIG}$, are interchanged. As printed, the expression would diverge for bins with no observed events. The constraints in Ref.~\cite{Croon:2020wpr} were computed with the correct expression, equivalent to Eq.~\eqref{eq:kappa}, and are unaffected.} We set limits at $\kappa=\chi^2_2({\rm CL})$, which for the default 90\% CL gives $\kappa=4.61$. With two degrees of freedom, a single empty bin, for which $\kappa=2N^{\rm EDO}$, reproduces the classical Poisson upper limit $N^{\rm EDO}=-\ln(1-{\rm CL})$ of Eq.~\eqref{eq:poissonUL} at any CL ($\ln10\simeq2.30$ at 90\% CL). The binned analysis therefore reduces to the counting limit in the foreground-free regime.
\end{itemize}
More generally, \texttt{EMC\textsuperscript{2}} accepts a per-bin foreground expectation $N_i^{\rm FG}$. This is given either directly or by integrating a model $dN^{\rm FG}/dt_{\rm E}$ over each bin, and Eq.~\eqref{eq:kappa} is then evaluated with $N_i^{\rm obs}\to N_i^{\rm FG}$. Where $N_i^{\rm FG}=N_i^{\rm obs}$, this is the statistic above. Where $N_i^{\rm FG}$ is a model prediction, it is the value of $\kappa$ expected if the observed counts equalled the foreground prediction. The resulting limit is then an expected sensitivity, rather than a limit conditioned on the data in those bins. 

The confidence level is set by the user for the Poisson and binned methods (by default 95\% and 90\%, respectively), while the unbinned likelihood uses 95\% by default.


\section{Constraints on extended object dark matter fractions}\label{sec:examples}
We now apply our formalism in the previous section to derive limits in three different scenarios.
We first revisit the EROS-2 Magellanic Cloud and OGLE-IV Galactic bulge limits of Ref.~\cite{Croon:2020wpr}. We then vary the Milky Way halo model and apply the same lens profiles to the recent OGLE search towards the LMC. Throughout this section, a limit on $f_{\rm EDO}$ refers to a population with a single mass $M$, radius $R_{90}$ and density profile, though it is straightforward to generalize the limits. In particular, \verb|EDObounds| \cite{Croon:2024jhd} contains the functionality to recast constraints on a monochromatic population to those that would result from any other mass function, such as a lognormal one. The source fields, numbers of monitored stars and observing times for the three surveys are listed in Table~\ref{tab:surveys}.

\begin{table}[htbp]
\centering
\begin{tabular}{lllll}
\hline
survey & source field & $(D_{\mathrm{S}}, \ell, b)$ & $N_\star$ & $T_{\mathrm{obs}}$ (day) \\
\hline\hline
\multirow{2}{*}{EROS-2} & LMC & $(50\text{ kpc}, 280.46^\circ, -32.89^\circ)$ & $5.49 \times 10^6$ & \multirow{2}{*}{2500} \\
 & SMC & $(60\text{ kpc}, 302.81^\circ, -44.33^\circ)$ & $0.86 \times 10^6$ & \\
\hline
OGLE-IV & MW Bulge & $(8.5\text{ kpc}, 1.09^\circ, -2.39^\circ)$ & $4.88 \times 10^7$ & 1826 \\
\hline
\multirow{2}{*}{OGLE-III/IV} & LMC (III+IV) & \multirow{2}{*}{$(50\text{ kpc}, 280.46^\circ, -32.89^\circ)$} & $5.50 \times 10^7$ & 7000 \\
 & LMC (IV only) & & $2.37 \times 10^7$ & 4000 \\
\hline
\end{tabular}
\caption{Surveys used in this work: heliocentric distance $D_{\rm S}$ and Galactic coordinates $(\ell,b)$ of each source field, number of monitored source stars $N_\star$, and duration of the observations $T_{\rm obs}$. For the OGLE search towards the LMC, fields with both OGLE-III and OGLE-IV photometry and fields with OGLE-IV photometry only are listed separately; this split of the source counts of Ref.~\cite{Mroz:2024wag} was computed by us.}
\label{tab:surveys}
\end{table}

\subsection{Comparison with the 2020 limits}\label{sec:Reproduce}
We test our formalism through a first comparison to the existing EDO limits of Ref.~\cite{Croon:2020wpr}, which are the ones currently implemented in \verb|EDObounds| \cite{Croon:2024jhd} for which the point-source limit is a good approximation. To do so, we adopt the cored isothermal Milky Way halo and include only Milky Way dark lenses for this comparison. For EROS-2 we evaluate Eq.~\eqref{eq:Nevents} separately for the LMC and SMC, using the efficiency and number of monitored stars appropriate to each field. We sum the two expected counts before applying Eq.~\eqref{eq:poissonUL}. The analysis in Ref.~\cite{Croon:2020wpr} used one candidate across the two fields, corresponding to an upper limit of 3.89 signal events at 90\% confidence~\cite{Tisserand:2006zx,Croon:2020wpr}. For the OGLE-IV bulge sample, the distribution of events in crossing time carries much of the sensitivity. We use the binned statistic of Eq.~\eqref{eq:kappa} with the reference threshold $\kappa=4.61$~\cite{Niikura:2019kqi,Croon:2020wpr}. Moreover, we adopt here an upper limit at 90\% confidence to facilitate comparison with the earlier EDO limits.

\begin{figure}[h]
    \centering
    \includegraphics[width=0.93\linewidth]{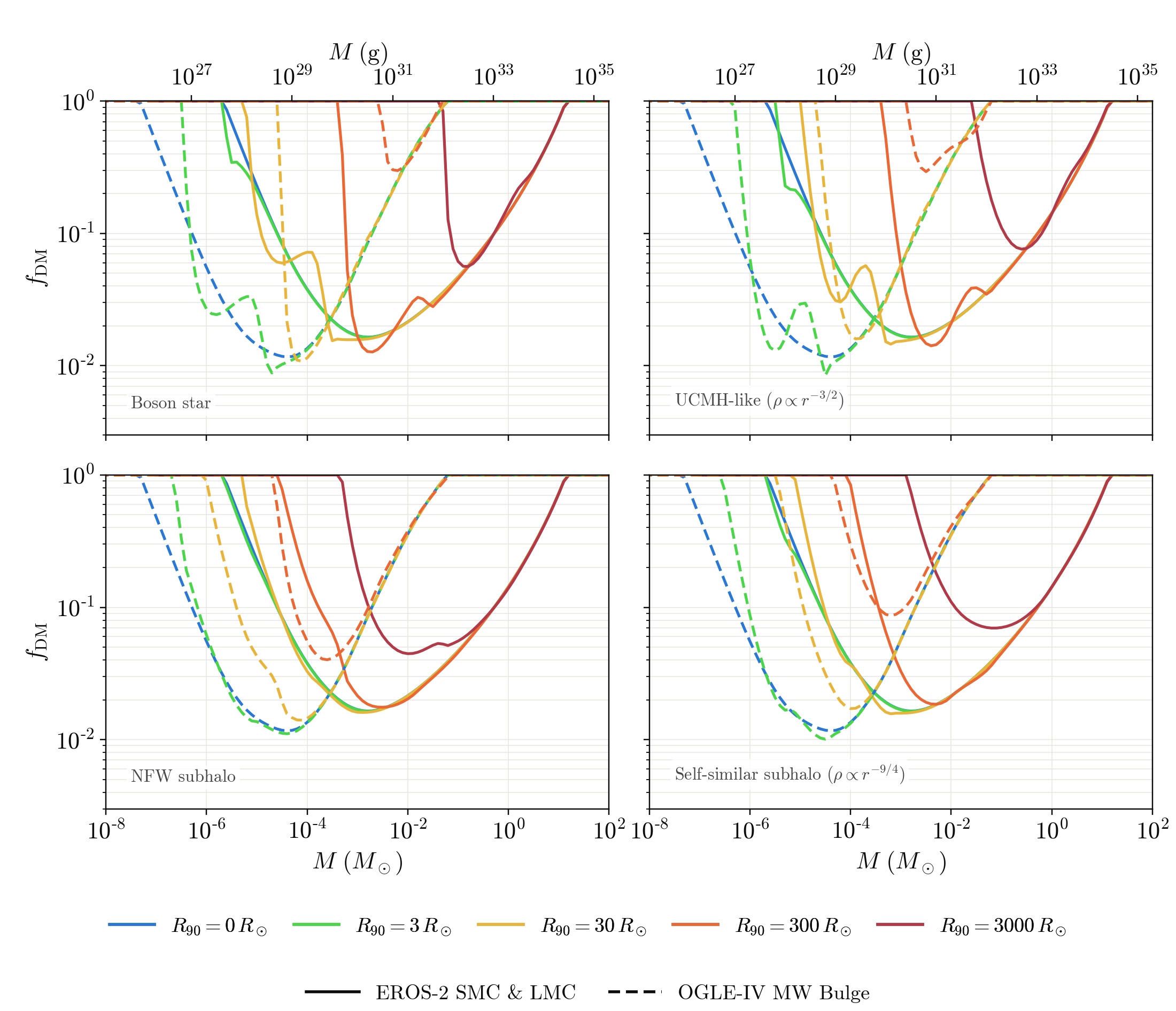}
    \caption{Reproducing the EROS-2 2020 $90\%$ CL constraints towards the Magellanic Clouds and the OGLE-IV 2020 $90\%$ CL constraints towards the Milky Way bulge for microlensing by EDOs of various radii, using a cored isothermal profile for the Milky Way halo \& a DM circular speed of $200$km/s.}
    \label{fig:EROS2SLMCandOGLEIVMWReproduce}
\end{figure}

In Fig.~\ref{fig:EROS2SLMCandOGLEIVMWReproduce}  we plot constraints at fixed $R_{90}$. For fixed $R_{90}$, decreasing $M$ increases $R_{90}/R_{\rm E}$ at every lens distance, and the departure from the point-lens limit therefore appears first on the low-mass side of the exclusion curve. As was found in~\cite{Croon:2020wpr}, its shape depends appreciably on the profile. In particular, for boson stars and halos with $\rho\propto r^{-3/2}$, the limit can strengthen locally before it weakens sharply. This behaviour is consistent with the enhancement of $u_{\rm T}$ near a radial caustic. At sufficiently large $M$, all four profiles approach the same point-lens limit. The bulge and Magellanic Cloud surveys reach this regime at different masses because their lens distances, and hence their Einstein radii, differ.

\begin{figure}[h]
    \centering
    \includegraphics[width=0.62\linewidth]{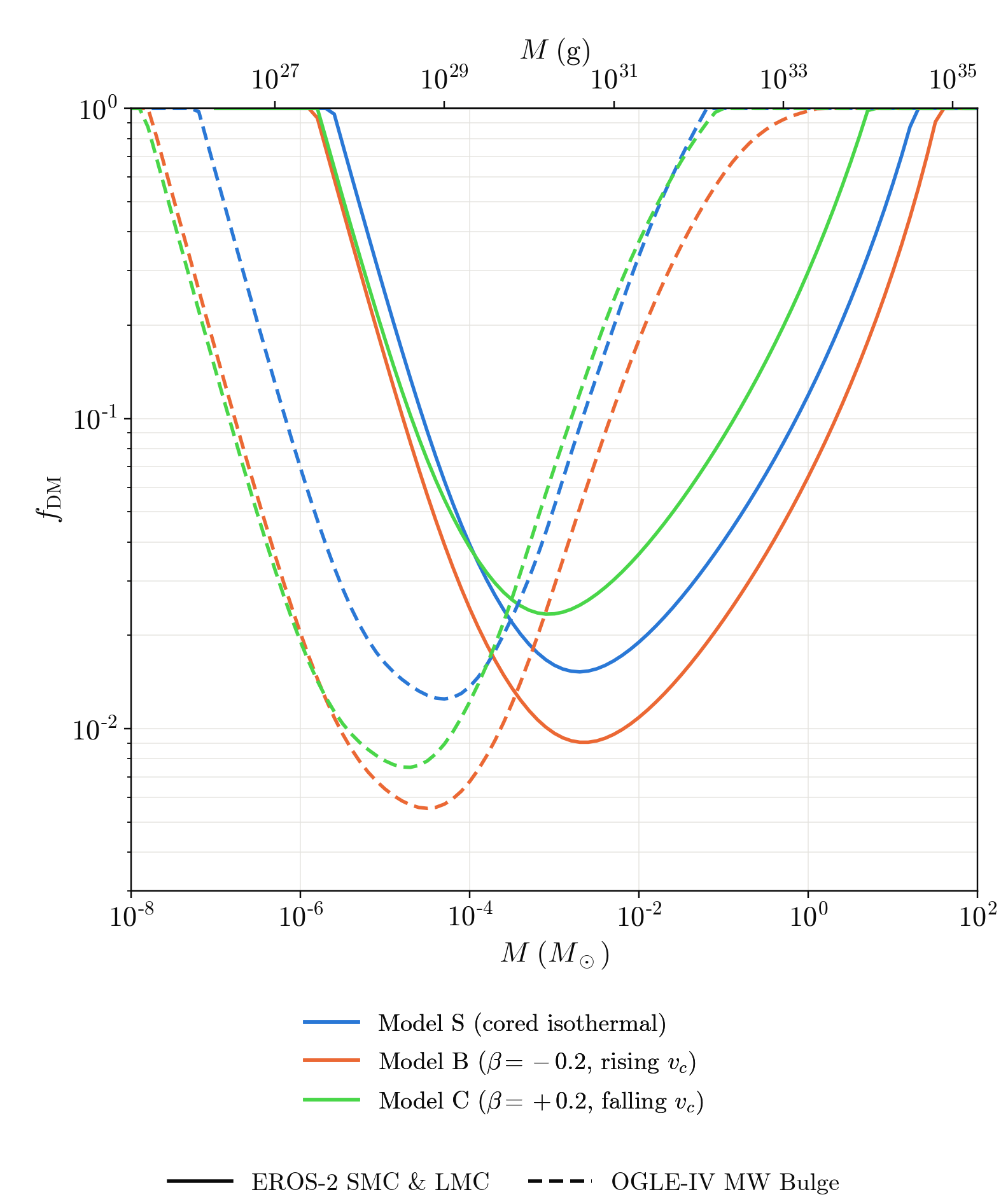}
    \caption{Reproducing the EROS-2 2020 $90\%$ CL constraints towards the Magellanic Clouds and the OGLE-IV 2020 $90\%$ CL constraints towards the Milky Way bulge for microlensing by point lenses, but using the ``S" ($\rho_\odot=0.008\,M_\odot\,{\rm pc}^{-3}$, $r_c = 5$ kpc, $v_c = 220$ km/s), ``B" ($\beta = -0.2$, $r_c=5$ kpc, $v_a=200$ km/s) and ``C" ($\beta = +0.2$, $r_c=5$ kpc, $v_a=180$ km/s) galactic models referenced by \cite{Green:2017qoa}.}
    \label{fig:EROS2SLMCandOGLEIVMWPLVelocities}
\end{figure}

\subsection{Dependence on galactic model}\label{sec:GalacticModel}

\begin{figure}[h]
    \centering
    \includegraphics[width=0.90\linewidth]{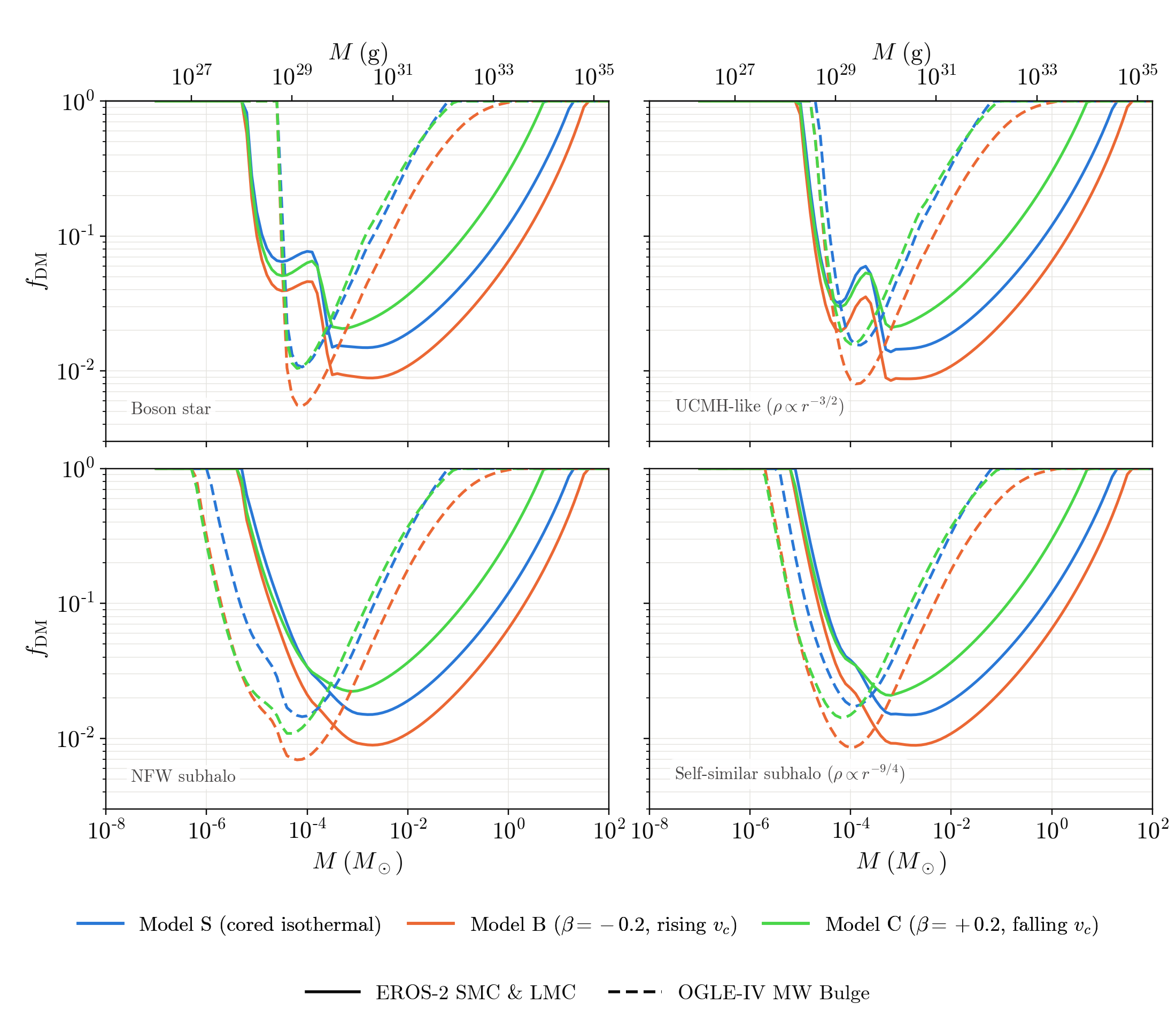}
    \caption{Reproducing the EROS-2 2020 $90\%$ CL constraints towards the Magellanic Clouds and the OGLE-IV 2020 $90\%$ CL constraints towards the Milky Way bulge for microlensing by various EDOs of $R_{90} = 30 R_\odot$, but using the ``S" ($\rho_\odot=0.008\,M_\odot\,{\rm pc}^{-3}$, $r_c = 5$ kpc, $v_c = 220$ km/s), ``B" ($\beta = -0.2$, $r_c=5$ kpc, $v_a=200$ km/s) and ``C" ($\beta = +0.2$, $r_c=5$ kpc, $v_a=180$ km/s) galactic models \cite{Green:2017qoa}.} 
    \label{fig:EROS2SLMCandOGLEIVMWEDOVelocities}
\end{figure}

We then explore the dependence on the assumed galactic model. To this end, we compare the standard cored isothermal halo (model~S) with the Evans halos B and C described in Subsec.~\ref{sec:DMdensity}, following Refs.~\cite{Green:2017qoa,Green:2025dut}.\footnote{Model S has the same cored shape as the halo of Subsec.~\ref{sec:Reproduce}, but a different normalisation and velocity scale ($v_c=220$\,km/s instead of $200$\,km/s), so its curves in Figs.~\ref{fig:EROS2SLMCandOGLEIVMWPLVelocities} and~\ref{fig:EROS2SLMCandOGLEIVMWEDOVelocities} need not coincide with those of Fig.~\ref{fig:EROS2SLMCandOGLEIVMWReproduce}.} Model~B has a rising outer rotation curve and contains more mass within the orbit of the LMC, while model~C has a falling outer rotation curve and contains less. Changing the model alters both the number of lenses along the line of sight and their transverse velocities. The former weights the rate through $\rho_{\rm DM}/M$, while the latter sets the flux of lenses and the fraction of events that fall within the survey's range of efficient detection.

We compare the effect of varying these halo models in Fig.~\ref{fig:EROS2SLMCandOGLEIVMWPLVelocities} for point-like lenses. Towards the Magellanic Clouds, model~B gives the strongest EROS-2 point-lens limit near peak sensitivity and on the high-mass side. Around their respective minima, models~B and C give limits of approximately one and two per cent, respectively. Towards the bulge, both Evans models give tighter limits than model~S near peak sensitivity. The bulge sightline samples the inner Galaxy, so the ranking of the halos by their mass within $50\,{\rm kpc}$ does not determine the ranking of the bulge limits. The changes in shape at either end of the mass range also reflect the timescale dependence of the efficiency.

We generalise these findings to EDOs of different profiles and radius $R_{90}=30\,R_\odot$ 
in Fig.~\ref{fig:EROS2SLMCandOGLEIVMWEDOVelocities}. At fixed $M$ and $R_{90}$, changing the halo changes the relative weight of lenses with different $R_{90}/R_{\rm E}$ and hence different $u_{\rm T}$. Interestingly, the OGLE-IV constraints for boson stars extend to lower masses than the EROS-2 constraints. The benchmarks in Fig.~\ref{fig:EROS2SLMCandOGLEIVMWEDOVelocities} illustrate why a halo correction inferred from the point-lens curve need not apply to an extended lens of the same mass. 

For the EROS-2 observations of the LMC, Refs. ~\cite{Green:2017qoa,Green:2025dut} found that model B gives a tighter point-lens bound than the isothermal S, which in turn is tighter than model C, and this effect is more pronounced at the high-mass end of the curve. That matches what we find here. Ref.~\cite{Green:2025dut} explains this by the part of the timescale distribution that the survey samples at each mass. Light lenses have typical timescales below the detection threshold, so the detected events lie in the long-duration tail. These come from lenses with almost no transverse motion, weighted along the line of sight by $x^2(1-x)^2\tilde\rho(x)$ with $\tilde\rho=\rho/\rho_\odot$, and for a Maxwellian distribution their rate scales as $\rho_\odot/v_c^2$. In a self-gravitating halo of fixed shape $v_c^2\propto\rho_\odot$: a denser halo contains more lenses, but its broader velocity distribution leaves fewer of them nearly at rest. The normalization therefore largely cancels, and the long-duration rate changes by only about $10\%$ between models. At the lowest masses models B and C almost coincide, and both extend to masses about $1.6$ times smaller than model S.\footnote{The S curve behaves differently at low masses likely because Models B and C are self-consistent halos, for which this cancellation holds, whereas model S draws its velocities from the full $v_c=220\,{\rm km\,s^{-1}}$ rotation speed, which includes the disc, while its density is that of the halo alone (its halo alone gives $v_c\approx130\,{\rm km\,s^{-1}}$ at the Sun). As a result, its $\rho_\odot/v_c^2$ is about three times lower, and its long-duration rate is lower too.} Heavy lenses have typical timescales longer than the survey can follow, so their detected events lie in the short-duration tail, $d\Gamma/dt_{\rm E}\propto\rho_\odot v_c^4\,t_{\rm E}^2$. This tail is dominated by lenses close to the observer, where $R_{\rm E}$ is small, so the local density and circular speed add up rather than cancel. This is the same split that also explains the shape of our own curves in Sec.~\ref{sec:currentlimits}, so the two analyses reflect the same physics. The high-mass threshold and tightest-$f$ value in Ref.~\cite{Green:2025dut} shift by factors of $\sim 7$ and $\sim 2.5$ respectively between B and C, so the direction and rough magnitude of the astrophysical systematic agree well between the two calculations. Our Galactic bulge results and the extension to finite-size lenses have no counterpart in Refs.~\cite{Green:2017qoa,Green:2025dut}, which consider only the LMC sightline and point lenses (PBHs).

\subsection{Current microlensing limits on EDOs}
\label{sec:currentlimits}
\begin{figure}[h]
    \centering
    \includegraphics[width=0.95\linewidth]{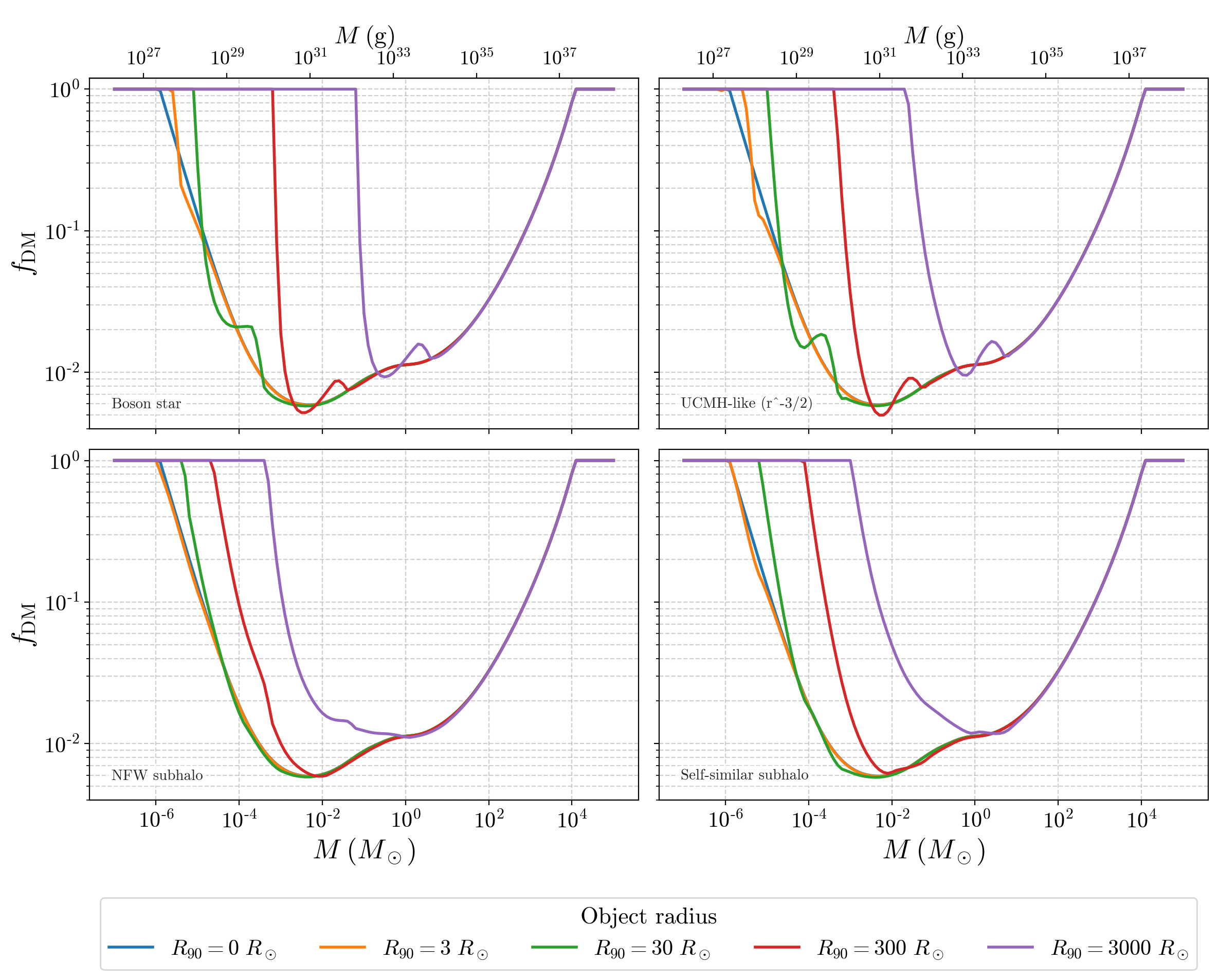}
    \caption{Novel OGLE-III+IV $95\%$ CL constraints (Bayesian method) towards the LMC for microlensing by EDOs of various radii, using a contracted NFW profile for the Milky Way halo and a cusped profile for the LMC halo, with radius-dependent DM circular velocities. 
    }
    \label{fig:OGLEIVLMCNew}
\end{figure}

\begin{figure}
    \centering
    \includegraphics[width=0.65\linewidth]{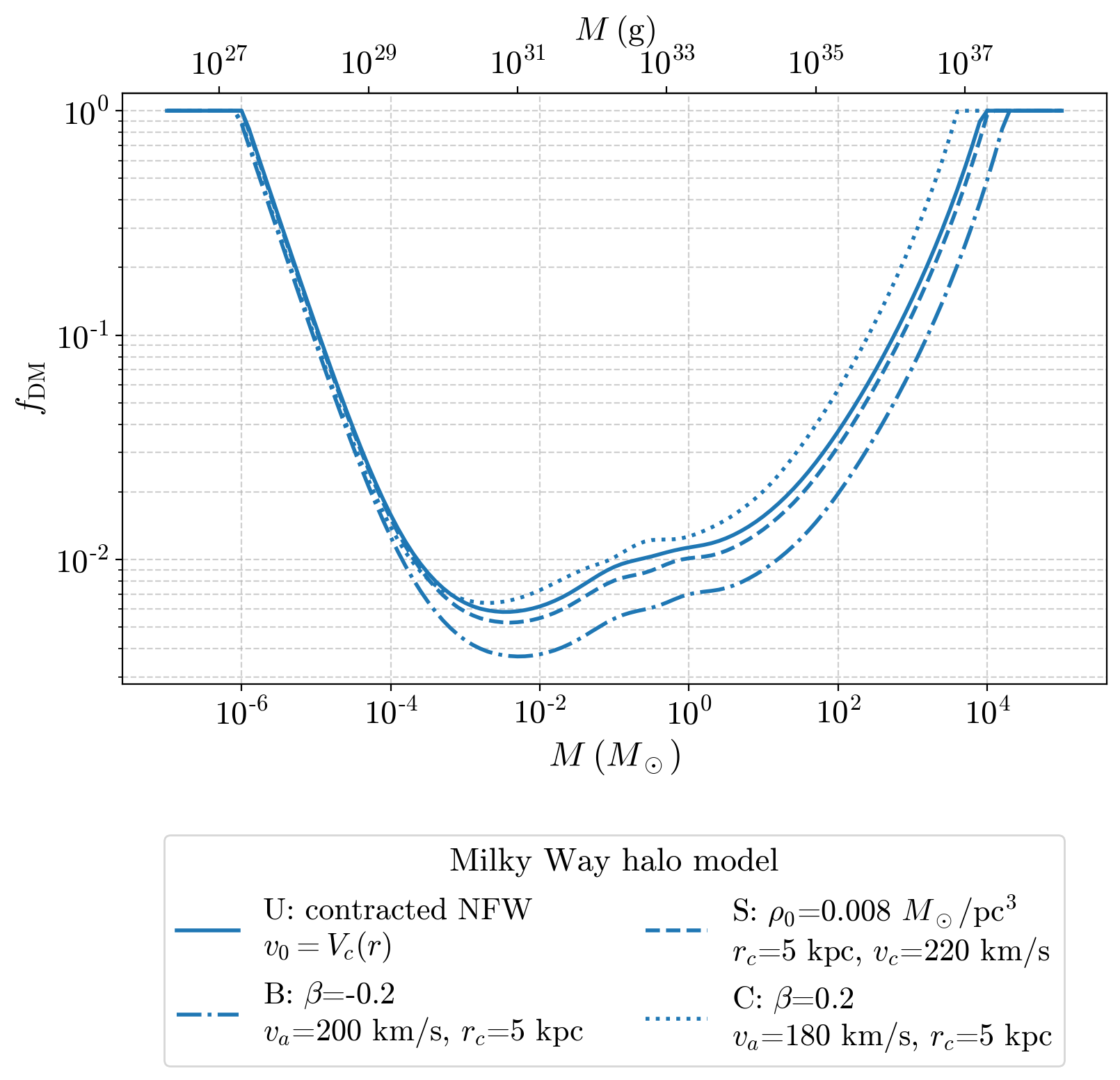}
    \caption{Reproducing the OGLE-III+IV 2024 $95\%$ CL constraints (Bayesian method) towards the LMC for microlensing by point lenses (contracted NFW ``U" model), which is distinct from the ``S" model's isothermal density profile. Also presenting the ``B" and ``C" galactic models referenced by ~\cite{Green:2017qoa}, which have rising and falling rotation curves respectively.
    }
    \label{fig:OGLEIVLMCPLVelocities}
\end{figure}

\begin{figure}
    \centering
    \includegraphics[width=0.97\linewidth]{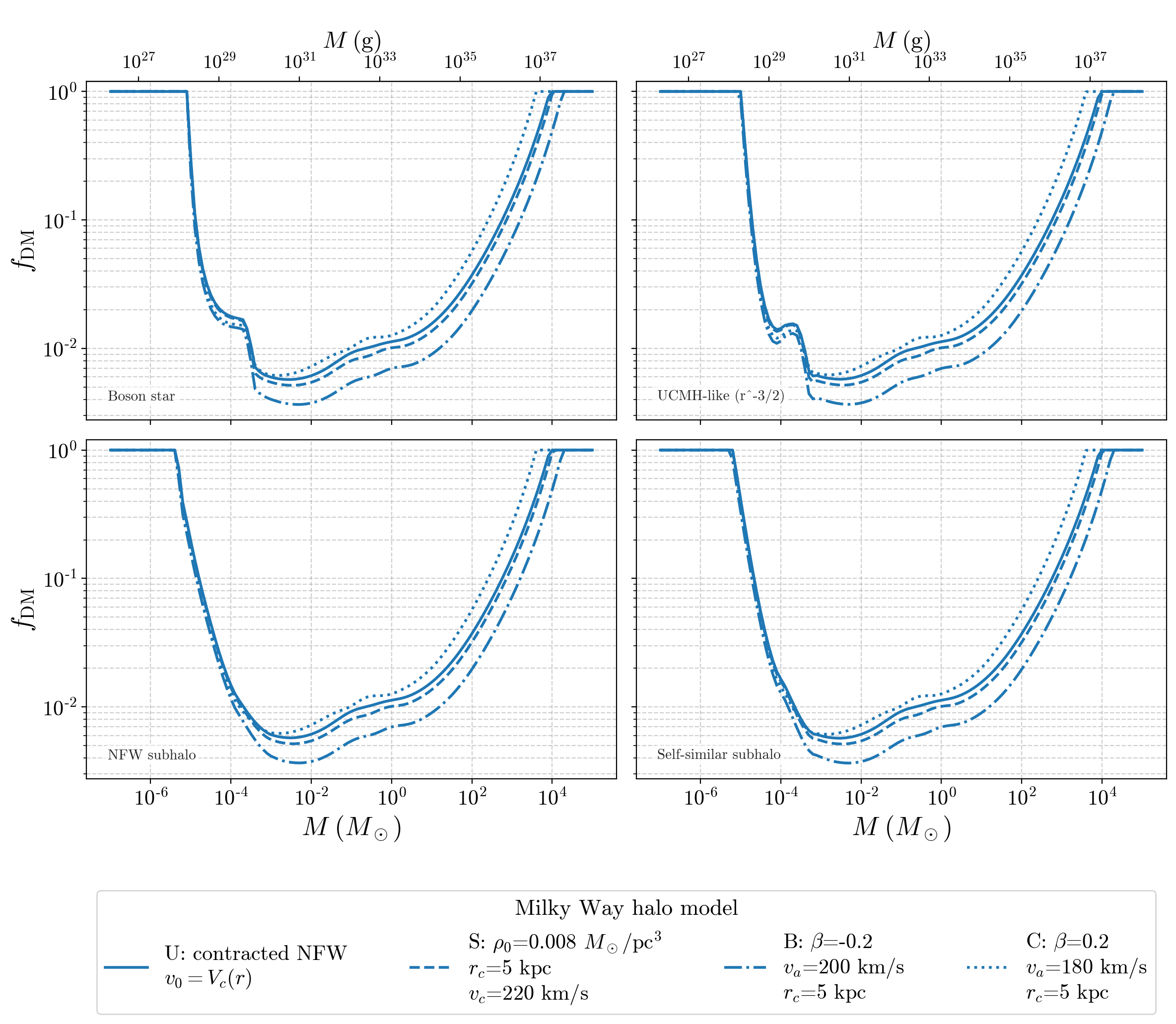}
    \caption{Novel OGLE-III+IV $95\%$ CL constraints (Bayesian method) towards the LMC for microlensing by EDOs of $R_{90} = 30 R_{\odot}$ using the contracted NFW ``U" model, which is distinct from the ``S" model's isothermal density profile. Also presenting the ``B" and ``C" galactic models referenced by ~\cite{Green:2017qoa}, 
    which have rising and falling rotation curves respectively.}
    \label{fig:OGLEIVLMCEDOSVelocities}
\end{figure}

We now apply \texttt{EMC\textsuperscript{2}} to the 20-year OGLE search towards the LMC~\cite{Mroz:2024mse,Mroz:2024wag}, which has so far been interpreted only for point-like lenses. Fig.~\ref{fig:OGLEIVLMCNew} shows the resulting limits for the four EDO profiles with $R_{90}$ between $0$ and $3000\,R_\odot$. Figs.~\ref{fig:OGLEIVLMCPLVelocities} and~\ref{fig:OGLEIVLMCEDOSVelocities} show how the point-lens limit and the limit for $R_{90}=30\,R_\odot$ change when the contracted Milky Way halo is replaced by models S, B and C.

We use the unbinned likelihood of Eq.~\eqref{eq:unbinnedL} and quote Bayesian 95\% credible upper limits with a flat prior on $f_{\rm EDO}\in[0,10]$, as in ~\cite{Mroz:2024mse}. The data are the 13 events of the statistical sample of ~\cite{Mroz:2024wag}. For the foreground we take the $t_{\rm E}$ distribution of LMC self-lensing plus Milky Way disc lenses from ~\cite{Mroz:2024mse}, for their disc model based on ~\cite{Cautun:2019eaf}.

The efficiency is dependent on the field. Ref.~\cite{Mroz:2024wag} provides detection efficiencies for 43 fields observed during both OGLE-III and OGLE-IV, and for 195 fields observed during OGLE-IV only; 25 fields appear in both lists. These efficiencies are defined per source star brighter than $I=22$. We therefore pair them with the source counts from the same paper, which are corrected for blending and for Milky Way foreground stars and total $7.87\times10^{7}$ stars. Each field is assigned to the long baseline if it has OGLE-III photometry and to the short baseline otherwise, giving $5.50\times10^{7}$ and $2.37\times10^{7}$ stars, respectively. The corresponding exposures, $T_{\rm obs}=7000$ and $4000$ days, are the time windows over which ~\cite{Mroz:2024wag} drew the peak times of their simulated events. We evaluate Eq.~\eqref{eq:Nevents} for every field and baseline with its own efficiency and sum the results. All fields share a single line of sight towards the LMC centre, i.e. we neglect the spread of the fields across the face of the LMC. \\

For the Milky Way we adopt the contracted halo (model U of Subsec.~\ref{sec:DMdensity}) 
with the default $M_{200}=0.97\times10^{12}M_\odot$ and $c=9.4$, as in ~\cite{Mroz:2024mse}. It has a local DM density of $0.31\,{\rm GeV\,cm^{-3}}$ and $M_{\rm DM}(<50\,{\rm kpc})\simeq3.3\times10^{11}M_\odot$. Again following ~\cite{Mroz:2024mse}, the lens velocities follow the Maxwellian of Eq.~\eqref{eq:maxwell} with $v_0(r)=V_{\rm c}(r)$, the circular velocity of the full model. The LMC halo is the Hernquist profile of Sec.~\ref{sec:review} with $\rho_0=0.18\,{\rm GeV\,cm^{-3}}$ and $r_s=17.1\,$kpc, i.e.\ a total mass of $1.5\times10^{11}M_\odot$, as in ~\cite{Mroz:2024mse}. Its lenses also follow a Maxwellian with $v_0=V_{\rm c}(r)$, now the circular velocity of the LMC halo itself, evaluated at the distance $(1-x)D_{\rm S}$ from the LMC centre. For Figs.~\ref{fig:OGLEIVLMCPLVelocities} and~\ref{fig:OGLEIVLMCEDOSVelocities} we replace U by the models S, B and C of Sec.~\ref{sec:review} and keep the LMC halo and all survey inputs fixed. \\

The solid curve of Fig.~\ref{fig:OGLEIVLMCPLVelocities} (equivalently, the $R_{90}=0$ curves of Fig.~\ref{fig:OGLEIVLMCNew}) is our point-lens limit for model U. The shape follows from the timescales, $\langle t_{\rm E}\rangle\approx62\,{\rm d}\,(M/M_\odot)^{1/2}$~\cite{Mroz:2024mse}. At low masses only the slowest lenses produce events longer than a few days, where the efficiency becomes appreciable. Towards high masses the number of lenses falls as $1/M$ and $t_{\rm E}$ approaches the $\simeq19$-year baseline. For $M\gtrsim10^{2}\,M_\odot$ none of the observed events is compatible with the signal. Between $\sim10^{-2}$ and $\sim10\,M_\odot$, by contrast, the observed timescales overlap those of the signal. The likelihood then allows some of the events to be due to EDOs, which keeps the limit near $1\%$ from $\sim0.1$ to a few solar masses. 

Ref.~\cite{Mroz:2024mse} quotes two kinds of limit. The ``strict'' limits assume that all 13 events are due to known stellar populations, so that the likelihood reduces to $e^{-N^{\rm EDO}}$. The ``relaxed'' limits use the full likelihood with the observed events and a foreground model, and are given for two Milky Way disc models. Our statistic corresponds to their relaxed limit for the disc model of Ref.~\cite{Cautun:2019eaf}, whose foreground we adopt. That limit gives $f<1\%$ for $3.4\times10^{-4}$--$0.22\,M_\odot$ and $f<10\%$ for $1.7\times10^{-5}$--$840\,M_\odot$, close to our ranges. Over the whole range $3\times10^{-6}$--$10^{4}\,M_\odot$, our curve coincides with the relaxed limit of ~\cite{Mroz:2024mse} shifted to slightly lower masses, which could be explained by lower typical transverse speeds in our calculation. A natural candidate is the motion of the line of sight itself, due to the motions of the observer and of the LMC, which \texttt{EMC\textsuperscript{2}} neglects by centering the transverse-velocity distribution on $v_\perp=0$. Both motions are comparable to the halo velocity dispersion, and including them would raise the typical $v_\perp$ and move our limits towards higher masses. \\

Fig.~\ref{fig:OGLEIVLMCNew} shows the corresponding EDO limits. As for the 2020 limits in Fig.~\ref{fig:EROS2SLMCandOGLEIVMWReproduce}, at fixed $R_{90}$ the departures from the point-lens limit appear on the low-mass side. Increasing $M$ decreases $\tau_{\rm M}$, and above $M\sim10^{2}M_\odot$ all curves coincide, for every profile and radius considered. The upper end of the sensitive range, $M\simeq10^{4}\,M_\odot$, is set by the survey duration and the declining number of lenses, independently of the profile. The structure at lower masses is determined by $u_{\rm T}(\tau_{\rm M})$, which differs qualitatively between the profiles.\footnote{The boson star's threshold curve rises to a radial-caustic-like peak and then cuts off abruptly, a consequence of its finite central convergence. The UCMH-like profile's divergent core softens that same cutoff into a much more gradual decline. The NFW and self-similar halos, being extended and cuspy, decline the most slowly of all, so their low-mass edges shift smoothly with $R_{90}$ instead of terminating sharply. These $u_{\rm T}(\tau_{\rm M})$ features carry over into Fig.~\ref{fig:OGLEIVLMCNew}. Boson stars produce an abrupt low-mass edge, a brief dip below the point-lens limit where $u_{\rm T}>1$, a plateau above it once $u_{\rm T}<1$, and a sharp final cutoff at the caustic peak. The UCMH-like profile shows the same qualitative sequence, but its edge grows more slowly with size. The NFW and self-similar profiles depart smoothly and monotonically: the cutoff is not geometric but reflects $u_{\rm T}$'s slow decline shrinking the cross section and the event timescale together, which keeps them constrained to far lower masses than boson stars of the same size.} Lenses in the LMC halo lie closer to the source, so their Einstein radii are a factor $\sim2$ smaller than for Milky Way lenses of the same mass, and hence will have a greater contribution to the curves departing from the point lens behavior. \\

The source distance is the same as for EROS-2, and $\tau_{\rm M}$ depends mostly on geometry. The features in Fig.~\ref{fig:OGLEIVLMCNew} therefore occur at approximately the same masses as in the EROS-2 Magellanic Cloud limits of Fig.~\ref{fig:EROS2SLMCandOGLEIVMWReproduce}. The OGLE-III+IV limits are, however, stronger by a factor $\approx2.5$--$3$ at the minimum, despite the higher confidence level, and they extend to masses more than two decades higher. Taken together, Fig.~\ref{fig:OGLEIVLMCNew} constrains EDOs of all four profiles with $R_{90}\le300\,R_\odot$ to $f_{\rm EDO}\lesssim0.5$--$0.6\%$ near $M\sim3\times10^{-3}$--$10^{-2}M_\odot$, and to $f_{\rm EDO}<10\%$ over more than five decades in mass. Even for $R_{90}=3000\,R_\odot$ the limits remain at the percent level for $0.3\lesssim M/M_\odot\lesssim10$. \\

Fig.~\ref{fig:OGLEIVLMCPLVelocities} compares the point-lens limit for U with those for S, B and C. The limits are tightest for B, followed by S, U and C (in that order), which follows the dark matter column towards the LMC. The velocity differences between the models dominate at the high-mass end, where the limits reach $f_{\rm EDO}=1$. Model C has a falling rotation curve and $V_{\rm c}\simeq150\,$km/s along most of the line of sight. Its lenses are slow, so for heavy lenses $t_{\rm E}$ exceeds the survey baseline earlier. The rising rotation curve of B, with $V_{\rm c}\simeq230\,$km/s at $x=1/2$, has the opposite effect. The minimum also moves to lower mass for C ($\simeq2\times10^{-3}M_\odot$) and to higher mass for B ($\simeq6\times10^{-3}M_\odot$). At $M\lesssim10^{-4}M_\odot$, all four curves almost coincide with each other. Here only slow lenses produce detectable events, and the lower velocities of C compensate for its smaller column. Models U and S do not differ by much over the whole mass range because the line of sight to the LMC never comes closer than $8.4\,$kpc to the Galactic centre, where contraction has only a modest effect (so the two models have similar columns and similar velocities, $V_{\rm c}\simeq200$--$220\,$km/s for both). The spread between B and C, a factor $\approx1.7$ at the minimum, is comparable to that found for EROS-2 in Subsec.~\ref{sec:GalacticModel}. It is much larger than the difference between our analysis and that of Ref.~\cite{Mroz:2024mse} in the same mass range. \\

Fig.~\ref{fig:OGLEIVLMCEDOSVelocities} repeats this comparison for $R_{90}=30\,R_\odot$. For $M\gtrsim2\times10^{-3}M_\odot$, where $\tau_{\rm M}\lesssim0.35$ and $u_{\rm T}\simeq1$, the curves are indistinguishable from the point-lens curves of Fig.~\ref{fig:OGLEIVLMCPLVelocities}. At lower masses the extended-lens features occur at the same masses for all four halos. \\

\begin{figure}[t]
    \centering
    \includegraphics[width=0.77\linewidth]{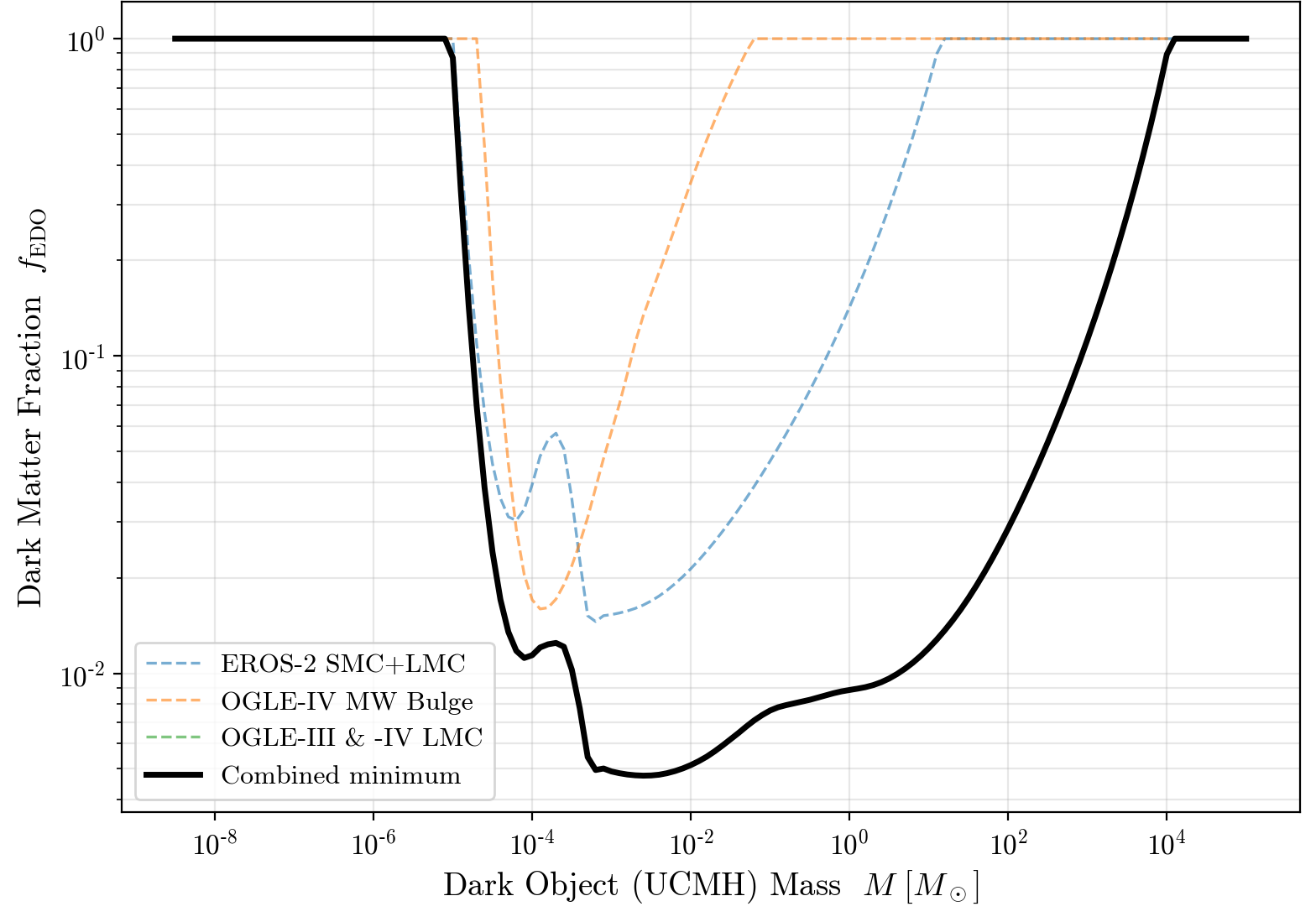}
    \caption{$90\%$ CL constraints from the combination of EROS-2 and OGLE-III/IV observations of the Magellanic Clouds and Milky Way bulge, for microlensing by Ultra Compact Minihalos of $R_{90} = 30 R_{\odot}$. The OGLE-LMC curve assumes a contracted NFW profile for the Milky Way halo  and a cusped profile for the LMC halo, with radius-dependent DM circular velocities. On the other hand, the EROS and OGLE-Bulge curves assume a cored isothermal profile for the Milky Way halo \& a DM circular speed of $200$km/s, while not including any dark lenses from the LMC halo. This plot of combined constraints is intended for ease of comparison, but the reader should be mindful of the (minor) effect of different modeling assumptions stated above.}
    \label{fig:UCMH30RCombinedConstraints}
\end{figure}

Fig.~\ref{fig:UCMH30RCombinedConstraints} combines the three searches for UCMH-like EDOs with $R_{90}=30\,R_\odot$, taking at each mass the strongest of the individual limits. This uses the second component of \texttt{EMC}$^2$, which reads the saved limit curves, interpolates each linearly in $\log M$ and $\log f_{\rm EDO}$ within its own mass range, treats it as unconstrained ($f_{\rm EDO}=1$) outside that range, and takes the minimum at each mass. The curves must therefore share the density profile and $R_{90}$. Where their sensitivities overlap, a combined likelihood of these independent data sets would generally give a somewhat stronger limit, so the envelope is conservative. All three curves are at 90\% confidence; for OGLE-III+IV this is the Bayesian 90\% credible limit, rather than the 95\% limit of Figs.~\ref{fig:OGLEIVLMCNew}--\ref{fig:OGLEIVLMCEDOSVelocities}.

\section{Discussion}

In this work we have derived updated Galactic microlensing constraints on EDOs using twenty years of OGLE observations towards the Large Magellanic Cloud, generalising existing constraints on point-like objects~\cite{Mroz:2024mse,Mroz:2024wag}. The increased exposure and sensitivity to long-duration events substantially improve upon previous EROS-2 and OGLE-IV constraints, extending the mass reach by more than two orders of magnitude. For the four density profiles considered here, the OGLE observations probe DM fractions below one per cent for objects with radii up to $R_{90}\lesssim300\,R_\odot$ near the peak sensitivity of the survey. Appreciable sensitivity persists even for objects with radii of several thousand solar radii.

We have also investigated the dependence of the inferred constraints on the assumed Galactic DM distribution and lens kinematics, and compared the predictions with the literature. Variations in the Galactic halo model affect both the normalisation and the mass dependence of the constraints. For extended lenses such as EDOs, these effects are compounded by the dependence of the lensing cross section on the lens distance through $R_{90}/R_{\rm E}$. The relative importance of these effects depends on the survey and the internal density profile of the lens, motivating a treatment in which the astrophysical, observational and lens-model assumptions can be varied independently. To facilitate such analyses as well as the recasting of future constraints, we release \href{https://github.com/digvijayroyvarier/EMC2---EDO-Microlensing-Constraint-Calculator}{\texttt{EMC\textsuperscript{2}}}, together with the survey inputs required to reproduce the results presented here.

Whilst it is more comprehensive than preceding calculations, several effects are not accounted for in the current implementation of \texttt{EMC\textsuperscript{2}}. Firstly, as made clear in Sec.~\ref{sec:review}, we adopt the point-source approximation throughout. As we noted, finite-source effects become important when the angular extent of the source is comparable to or larger than the angular Einstein radius of the lens. This generally reduces the sensitivity of microlensing searches at low lens masses with masses below $M_{fs}$ of eq.~\eqref{eq:mfs}. For the observational campaigns discussed in this work this is not typically relevant, but for example an extension to the constraints from the Subaru collaboration on the HSC would warrant such a treatment (e.g. \cite{Niikura:2017zjd,Smyth:2019whb,Croon:2020ouk}).
Secondly, we assume a monochromatic lens mass function. However, the resulting event-count constraints can readily be generalised to extended mass functions. This functionality is implemented in the publicly available \texttt{EDObounds} package \cite{Croon:2024jhd}, allowing also for a mass-dependent lens radius. 
Finally, we assume that EDOs trace the smooth DM distribution of their host halo. Spatial clustering of EDOs may introduce field-to-field variations in the expected number of events and invalidate the assumption of Poisson-distributed event counts, potentially weakening the inferred constraints (e.g.~\cite{Petac:2022rio,Gorton:2022fyb}). This effect could in principle be incorporated in the \texttt{EMC\textsuperscript{2}} calculations by specifying a cluster mass function and internal density profile, computing the expected microlensing event rate associated with individual clusters, and marginalising the likelihood over their spatial and velocity distributions.

Our results in this work substantially strengthen existing microlensing constraints on EDOs, and show these are not particularly sensitive to the Galactic halo model. In particular, for all four density profiles considered here, objects with radii enclosing 90\% of their mass of up to $300\,R_\odot$ can constitute at most a sub-percent fraction of the DM near the peak sensitivity of OGLE. The release of \texttt{EMC\textsuperscript{2}} allows future microlensing searches for PBHs to be readily reinterpreted as searches for EDOs.

\section*{Data availability}
No new observational data were generated in this work. All survey inputs are publicly available. We use the EROS-2 detection efficiency and candidate events~\cite{Tisserand:2006zx}, and the OGLE-IV Galactic-bulge detection efficiency and event-timescale distribution~\cite{Mroz:2017mvf,Niikura:2019kqi}. We also use the OGLE-III and OGLE-IV LMC per-field detection efficiencies, source-star counts and event list~\cite{Mroz:2024wag}, which are archived at Zenodo~\cite{OGLE_LMC_zenodo} and on the OGLE website (\url{https://www.astrouw.edu.pl/ogle/ogle4/LMC_OPTICAL_DEPTH/}). The expected Milky Way disc foreground was digitized from Extended Data figure~6b of ref.~\cite{Mroz:2024mse}. The processed inputs used by \texttt{EMC\textsuperscript{2}} are included in the \texttt{EMC\textsuperscript{2}} repository and its Zenodo archive~\cite{EMC2}. The OGLE per-field files are not redistributed; the repository's README explains how to obtain them.

\section*{Code availability}
\texttt{EMC\textsuperscript{2}}, comprising the EDO Microlensing Constraint Calculator (Tool~1) and the Combined Constraint Interpolator (Tool~2), is publicly available at \url{https://github.com/digvijayroyvarier/EMC2---EDO-Microlensing-Constraint-Calculator}. The version used for the results in this paper (v1.0.0) is archived at Zenodo~\cite{EMC2}.

\section*{Acknowledgments}
The research of DRV is supported in part by the NSF grant PHY-2515115. DC is supported by the STFC under Grant No.~ST/X000745/1 and ST/X003167/1.

Claude (Anthropic) was used to review the user prompts in the \texttt{EMC\textsuperscript{2}} code, to draft the documentation of the survey inputs and design the \LaTeX{} flowchart in appendix~\ref{app:flowchart}. The authors verified all code \& text produced this way and take full responsibility for the content of this paper.

\bibliographystyle{JHEP}
\bibliography{refs}

\clearpage
\appendix

\section{Calculation flowchart}
\label{app:flowchart}
\vspace{10pt}
\begingroup
\definecolor{fcfill}{RGB}{233,241,248}
\definecolor{fcblue}{RGB}{38,112,176}
\definecolor{fcgreen}{RGB}{0,150,110}
\definecolor{fccode}{RGB}{0,92,140}
\definecolor{fcorange}{RGB}{230,159,0}
\newlength{\fclabw}\setlength{\fclabw}{70pt}                              
\newlength{\fcgap}\setlength{\fcgap}{6pt}
\newlength{\fcR}\setlength{\fcR}{\dimexpr\linewidth-\fclabw-\fcgap\relax}   
\newlength{\fcavail}\setlength{\fcavail}{\dimexpr\fcR-14pt\relax}
\newlength{\fcL}\setlength{\fcL}{0.37\fcavail}                             
\newlength{\fcP}\setlength{\fcP}{0.30\fcavail}
\newlength{\fcB}\setlength{\fcB}{0.33\fcavail}
\setlength{\parindent}{0pt}\setlength{\parskip}{0pt}
\tcbset{
  fcbase/.style={enhanced, nobeforeafter, box align=top, halign=center, valign=center,
    arc=1.3pt, boxrule=0.5pt, boxsep=0pt, left=1.1mm, right=1.1mm, top=0.45mm, bottom=0.45mm,
    colback=fcfill, colframe=fcblue, fontupper=\fontsize{7.6}{9.0}\selectfont,
    before upper={\hyphenpenalty=10000\exhyphenpenalty=10000}},
  fcdef/.style={colframe=fcgreen, boxrule=1.1pt,
    overlay={\node[circle, fill=white, inner sep=0.4pt, text=fcgreen, font=\fontsize{8}{8}\selectfont]
      at ([xshift=-0.8pt,yshift=-0.8pt]frame.north east) {$\bigstar$};}},
  fcplain/.style={frame hidden, interior hidden,
    fontupper=\fontsize{7.4}{8.8}\selectfont\itshape\color{black!55}},
}
\newcommand{\fccode}[1]{{\fontsize{7.2}{9}\selectfont\ttfamily\color{fccode}#1}}
\newcommand{\fcb}[6][]{%
  \begin{tcolorbox}[fcbase, width=#2, equal height group=#3, #1]%
  {\fontsize{8.4}{9.6}\selectfont\bfseries #4}%
  \if\relax\detokenize{#5}\relax\else\enspace\fccode{#5}\fi
  \if\relax\detokenize{#6}\relax\else\par #6\fi
  \end{tcolorbox}}
\newcommand{\op}[1]{\texttt{#1}}
\newcommand{\cav}{{\color{fcorange}\bfseries !}\,}
\newcommand{\fcgrp}[1]{\rlap{\raisebox{2.2pt}{\fontsize{7.2}{8}\selectfont\itshape\color{black!55}#1}}}
\newcommand{\fcsep}{\hfil\hskip1pt{\color{black!22}\vrule width 0.4pt}\hskip1pt\hfil}
\newcommand{\fcstep}[3]{\parbox[t]{\fclabw}{\vspace{0pt}\raggedright
  \tikz[remember picture,overlay]\coordinate (fcs-#1-t) at (0,0);%
  {\fontsize{9.6}{11}\selectfont\bfseries #2}%
  \if\relax\detokenize{#3}\relax\tikz[remember picture,overlay]\coordinate (fcs-#1-b) at (0,0);%
  \else\par{\fontsize{7.4}{8.6}\selectfont\color{black!55}#3\tikz[remember picture,overlay]\coordinate (fcs-#1-b) at (0,0);\par}\fi}}
\newcommand{\fcnolab}{\hbox to\fclabw{\hfil}}
\newcommand{\fcrow}[2]{\par\nointerlineskip\noindent\hbox to\linewidth{#1\hskip\fcgap\hbox to\fcR{#2}}\par}
\newcommand{\fcskip}{\par\vskip 2pt}
\newcommand{\fcarrow}[2][]{\par\nointerlineskip\noindent\hbox to\linewidth{#1\hskip\dimexpr\fclabw+\fcgap\relax
  \hbox to\fcR{\hskip0.3\fcR\tikz[baseline=0pt]{\draw[-latex, black!65, line width=0.6pt] (0,0)--(0,-11pt);
  \node[overlay, anchor=west, inner sep=0pt, font=\fontsize{7.4}{8.8}\selectfont, text=black!60] at (4pt,-5.5pt) {#2};}\hss}}\par}

\fcrow{\fcstep{0}{0\enspace Method}{decides what Steps 4--6 ask}}{\hskip3pt
  \fcb[fcdef]{\fcL}{r0}{Unbinned likelihood}{L}{observed $t_E$ and a foreground model; frequentist or Bayesian; e.g.\ OGLE-III+IV LMC}\hfil
  \fcb{\fcP}{r0}{Poisson upper limit}{P}{number of candidates only, no foreground; e.g.\ EROS-2}\hfil
  \fcb{\fcB}{r0}{Binned $\kappa$ statistic}{B}{predicted counts per $t_E$ bin against $N_{\rm FG}$; e.g.\ OGLE-IV bulge}\hskip3pt}
\fcskip
\fcrow{\fcstep{1}{1\enspace Lens}{a list gives several panels or curves}}{%
  \fcgrp{profile}\fcb[fcdef]{0.35\fcR}{r1}{Built-in\,[1]}{0--4}{\op{0} uniform sphere, \op{1} boson star, \op{2} UCMH-like $r^{-3/2}$, \op{3} NFW, \op{4} self-similar $r^{-9/4}$}\hfil
  \fcb{0.20\fcR}{r1}{Custom $\rho(r)$}{5}{NumPy formula in \op{r}, then $r_{\max}$; \cav not in a list}%
  \fcsep
  \fcgrp{size}\fcb{0.40\fcR}{r1}{$R_{90}$\,[30]}{}{in $R_\odot$, e.g.\ \op{[0,~3,~30]}; \op{0}: point lens; $u_T(\tau_M)$ at $\mu_T=1.34$ tabulated up to $\tau_M=R_{90}/R_E=100$, none above}}
\fcskip
\fcrow{\fcstep{2}{2\enspace Survey}{source fields and exposure}}{%
  \fcgrp{field data}\fcb[fcdef]{0.32\fcR}{r2}{Field table}{combined}{rows $[D_S,\ell,b,N_\star]$, each with its own efficiency and foreground; exposure\,[4000\,d]}\hfil
  \fcb{0.66\fcR}{r2}{Many fields, one sightline}{per\_field\_bulk}{shared $(D_S,\ell,b)$\,[50\,kpc, $280.46^\circ$, $-32.89^\circ$]; a star-count file and a folder or archive of per-field efficiencies, matched by ID; \cav two baselines?\,[n] $\to$ exposures\,[7000\,/\,4000\,d]}}
\fcskip
\fcrow{\fcstep{3}{3\enspace Halos}{a list gives several line styles; S, B, C: defaults?\,[y]}}{%
  \fcgrp{Milky Way lenses}\fcb[fcdef]{0.235\fcR}{r3}{Model S}{S}{cored isothermal: $\rho_\odot$\,[0.008\,$M_\odot$\,pc$^{-3}$], $r_c$\,[5\,kpc]; constant $v_c$\,[220\,km/s]}\hfil
  \fcb{0.235\fcR}{r3}{Models B, C}{B, C}{power laws~\cite{evans1993simple,evans1994power}: $\beta$, $v_a$, $r_c$\,[$\mp0.2$, 200\,/\,180\,km/s, 5\,kpc]; self-consistent velocities}\hfil
  \fcb{0.50\fcR}{r3}{User-defined}{U}{\op{cored}, \op{cuspy}, \op{nfw}\,[0.151\,GeV\,cm$^{-3}$, 23.8\,kpc], \op{custom} $\rho(x)$: constant $v_0$\,[220\,km/s]; \op{contracted\_nfw}~\cite{Cautun:2019eaf}: $M_{200}$\,[$0.97\times10^{12}M_\odot$], $c$\,[9.4], $v_0=V_c(r)$\,[default]}}
\fcskip
\fcrow{\fcnolab}{%
  \fcgrp{Sun–Galactic-centre distance (to place the Milky Way lenses); source galaxy}\fcb{0.10\fcR}{r3b}{$R_\odot$}{}{[8.5\,kpc]}\hfil
  \fcb[fcdef]{0.65\fcR}{r3b}{Source-galaxy halo}{y}{centred on the sources: \op{cored}, \op{cuspy}\,[0.18\,GeV\,cm$^{-3}$, 17.1\,kpc], \op{nfw}, \op{custom}; $v_0$: its own $V_c(r)$\,[default], Jeans or constant\,[92\,km/s]}\hfil
  \fcb{0.19\fcR}{r3b}{Milky Way only}{n}{as in Ref.~\cite{Croon:2020wpr}}}
\fcskip
\par\nointerlineskip\noindent
\begin{tcolorbox}[enhanced, nobeforeafter, width=\linewidth, frame hidden, boxrule=0pt, boxsep=0pt,
  left=0pt, right=0pt, top=2pt, bottom=3pt, arc=0pt,
  interior code={\fill[black!4, rounded corners=3pt]
    ([xshift=\fclabw+\fcgap]interior.south west) rectangle (interior.north east);}]
\noindent\hbox to\linewidth{\hskip\dimexpr\fclabw+\fcgap\relax\hbox to\fcR{\hskip3pt
  \makebox[\fcL]{\fontsize{8.4}{9.6}\selectfont\bfseries L}\hfil
  \makebox[\fcP]{\fontsize{8.4}{9.6}\selectfont\bfseries P}\hfil
  \makebox[\fcB]{\fontsize{8.4}{9.6}\selectfont\bfseries B}\hskip3pt}}\par
\vskip 2pt
\fcrow{\fcstep{4}{4\enspace Data}{}}{\hskip3pt
  \fcb{\fcL}{r4}{Event timescales}{}{observed $t_E$ in days, as a list; \op{none}: expected sensitivity}\hfil
  \fcb{\fcP}{r4}{Candidates}{}{$N_{\rm obs}$\,[0]; confidence level CL\,[0.95]}\hfil
  \fcb{\fcB}{r4}{Bins}{}{edges in days; $N_{\rm FG}$: \op{curve}\,[default] or \op{direct}; CL\,[0.90], dof\,[2]}\hskip3pt}
\fcskip
\fcrow{\fcstep{5}{5\enspace Efficiency}{}}{\hskip3pt
  \fcb{\dimexpr\fcR-6pt\relax}{r5}{Detection efficiency $\varepsilon(t_E)$}{}{a $[t_E,\varepsilon]$ table\,[built-in OGLE-IV LMC], zero outside its range; one per row of the field table; read in Step 2 for \op{per\_field\_bulk}}\hskip3pt}
\fcskip
\fcrow{\fcstep{6}{6\enspace Foreground}{per field, as for 5}}{\hskip3pt
  \fcb{\fcL}{r6}{$dN_{\rm FG}/dt_E$}{}{built-in OGLE-IV LMC?\,[y], else a table or \op{none}; \mbox{histogram?\,[y]} $\to$ $\Delta\log_{10}t_E$\,[0.1]}\hfil
  \fcb[fcplain]{\fcP}{r6}{}{}{not asked: every candidate counts as signal}\hfil
  \fcb{\fcB}{r6}{As for L}{}{with \op{curve}, integrated over each bin; a limit only if $N_{\rm FG}$ are observed counts}\hskip3pt}
\fcskip
\fcrow{\fcstep{7}{Limit}{}}{\hskip3pt
  \fcb{\fcL}{r7}{Type of limit\,[F]}{F | B}{frequentist, $\Delta(2\ln L)=\chi^2_2({\rm CL})$ (5.99 at 95\%); Bayesian, flat prior on $[0,10]$}\hfil
  \fcb{\fcP}{r7}{Closed form}{}{\mbox{$N_{\rm EDO}\le\tfrac12\chi^2_{2(N_{\rm obs}+1)}({\rm CL})$}, Eq.~\eqref{eq:poissonUL}}\hfil
  \fcb{\fcB}{r7}{$\kappa$ threshold}{}{$\kappa\le\chi^2_{\rm dof}({\rm CL})$, Eq.~\eqref{eq:kappa} with $N_i^{\rm obs}\to N_i^{\rm FG}$}\hskip3pt}
\end{tcolorbox}\par
\fcarrow[{\tikz[remember picture,overlay]{%
    \foreach \a/\b in {0/1,1/2,2/3,3/4,4/5,5/6,6/7}{%
      \draw[-latex, black!55, line width=0.5pt] ([xshift=3.5pt,yshift=-3.5pt]fcs-\a-t |- fcs-\a-b) -- ([xshift=3.5pt,yshift=9.5pt]fcs-\b-t);}}}]{mass grid $10^{-7}$--$10^{2}\,M_\odot$, widened in 1.5-decade steps until $f_{\rm EDO}\approx1$}
\par\nointerlineskip\noindent\hbox to\linewidth{\hskip\dimexpr\fclabw+\fcgap\relax\hbox to\fcR{\hfil
  \begin{tcolorbox}[fcbase, colback=white, colframe=black!80, boxrule=0.9pt, arc=2pt, width=0.96\fcR, top=0.9mm, bottom=0.9mm]
  {\fontsize{9.2}{11}\selectfont $f_{\rm EDO}(M)$ for each profile $\times$ Milky Way model $\times$ $R_{90}$, capped at 1}\par
  plot\,[\op{EDO\_constraint\_plot.png}]: colour for $R_{90}$, line style for the Milky Way model\\
  curve files, prefix\,[none]: \op{PREFIX\_\_<profile>\_\_model=<X>\_\_R90=<R>.txt}
  \end{tcolorbox}\hfil}}\par
\fcarrow{curve files with columns $M\,[M_\odot]$ and $f_{\rm EDO}$}
\fcrow{\fcstep{8}{Tool 2}{combines curves}}{%
  \begin{tcolorbox}[enhanced, nobeforeafter, box align=top, width=\fcR, colback=black!4, frame hidden, arc=3pt,
    boxsep=0pt, left=3pt, right=3pt, top=3pt, bottom=3pt]
  \fcb{0.25\fcR}{r8}{Curve files}{}{a list or a folder of \op{.txt}; \cav same profile, $R_{90}$ and CL}\hfil
  \fcb{0.21\fcR}{r8}{Labels, grid}{}{legend labels\,[file names]; points per decade\,[20]}\hfil
  \fcb{0.24\fcR}{r8}{Combination}{}{$\log M$--$\log f$ in each range, $f=1$ outside; minimum}\hfil
  \fcb{0.26\fcR}{r8}{Output}{}{plot\,[\op{EDO\_combined}\allowbreak\op{\_plot.png}]; curve file\,[none]}
  \end{tcolorbox}}
\par\vskip 2pt
\noindent{\color{black!20}\rule{\linewidth}{0.4pt}}\par\vskip 1pt
\noindent\hbox to\linewidth{\hfil\fontsize{7.6}{9}\selectfont
  \textcolor{fcgreen}{$\bigstar$}\,default (Enter)\quad
  \cav caveat or extra input\quad
  \fccode{typed}\,what to enter\quad
  [\,]\,default value\hfil}\par
{\centering\fontsize{7.6}{9}\selectfont\color{black!70}
Answer the prompts from top to bottom; a table is a Python list, e.g.\ \op{[[3.4,~0.01],~[10.5,~0.08]]}, or a text file.\par}
\endgroup

\end{document}